\RequirePackage{fix-cm}
\documentclass[10pt,journal,compsoc]{IEEEtran}

\ifCLASSOPTIONcompsoc
  \usepackage[nocompress]{cite}
\else
  \usepackage{cite}
\fi

\usepackage{iftex}
\usepackage[T1]{fontenc}
\ifPDFTeX
  \usepackage[utf8]{inputenc}
\fi
\usepackage{upquote}
\usepackage{amsmath,amssymb,amsthm}
\usepackage{mathtools}
\usepackage{booktabs}
\usepackage{multirow}
\usepackage{array}
\usepackage{tabularx}
\usepackage{graphicx}
\usepackage{placeins}
\usepackage{listings}
\usepackage{algorithm}
\usepackage{algpseudocode}
\usepackage{tikz}
\usepackage{pgfplots}
\pgfplotsset{compat=1.18}
\usetikzlibrary{arrows.meta,positioning,shapes.geometric,calc,fit,backgrounds}
\usepackage{xcolor}
\usepackage{microtype}
\usepackage[colorlinks=true,linkcolor=blue!60!black,citecolor=blue!60!black,urlcolor=blue!60!black]{hyperref}

\newif\ifincludeappendix
\includeappendixfalse 
\newcommand{\appref}{\ifincludeappendix Appendix~\ref{app:protocols}\else Appendix~A (Supplemental Material)\fi}

\theoremstyle{definition}
\newtheorem{definition}{Definition}
\newtheorem{observation}{Observation}
\newtheorem{remark}{Remark}

\definecolor{codebg}{RGB}{248,249,251}
\definecolor{codeframe}{RGB}{215,220,228}
\definecolor{kwcolor}{RGB}{0,70,155}
\definecolor{cmtcolor}{RGB}{95,105,115}

\lstdefinelanguage{Outline}{
  morekeywords={let,if,else,true,false,null,this,filter,map,order_by,order_desc_by,take,first,last,count,sum,avg,min,max,distinct,group_by,to_list,nearest,nearest_residual,fts,fts_residual,gather,scatter,reweight,blend,gate,mmr,rerank,diversify,union,except,contains,to_lower},
  sensitive=true,
  morecomment=[l]{//},
  morestring=[b]"
}

\makeatletter
\let\orig@lst@MakeCaption\lst@MakeCaption
\def\lst@MakeCaption#1{\orig@lst@MakeCaption{#1}\if#1t\vspace{6pt}\fi}
\makeatother

\newcommand{\BgePassPerSec}{4.8}

\newcommand{\DentHpInv}{21.62}

\newcommand{\DentHpN}{74}

\newcommand{\DentInvRate}{39.57}
\newcommand{\DentLift}{4.42}
\newcommand{\DentLiftPval}{0.0001}
\newcommand{\DentMuInv}{52.27}

\newcommand{\DentMuN}{88}

\newcommand{\DentNInv}{93}
\newcommand{\DentNPairs}{235}
\newcommand{\DentRestoredPct}{76.34}
\newcommand{\DentTwInv}{42.47}

\newcommand{\DentTwN}{73}

\newcommand{\DentWinProv}{90.64}
\newcommand{\DentWinPval}{0.0001}
\newcommand{\DentWinUncond}{60.43}
\newcommand{\DentZProv}{2.33}
\newcommand{\DentZUncond}{-2.09}
\newcommand{\FairHrdADten}{69.98}

\newcommand{\FairHrdDeltaHitsFour}{1.20}
\newcommand{\FairHrdDeltaHitsTen}{2.62}
\newcommand{\FairHrdHitsFour}{81.46}
\newcommand{\FairHrdHitsTen}{89.62}

\newcommand{\FairHrdMAP}{46.68}
\newcommand{\FairHrdPvalADten}{0.0001}
\newcommand{\FairHrdPvalHitsFour}{0.0842}
\newcommand{\FairHrdPvalHitsTen}{0.0001}
\newcommand{\FairHrdPvalMAP}{0.1931}
\newcommand{\FairHrdSFfour}{81.37}
\newcommand{\FairHrdSFten}{89.53}

\newcommand{\FlatMacroRFive}{68.98}

\newcommand{\FlatRrMacroRFive}{73.42}

\newcommand{\GainHeavyOverSameLLMThinkMuAGFive}{9.00}

\newcommand{\GainHeavyOverSameLLMThinkRFive}{2.48}

\newcommand{\GainLightOverFlatRrRFive}{13.90}

\newcommand{\GcpPairedTrials}{202}

\newcommand{\GcpRagPvalRFive}{0.0001}

\newcommand{\GcpRagWithRFive}{61.7}

\newcommand{\GcpRagWithoutRFive}{0.0}
\newcommand{\GcpRepairPval}{0.0001}
\newcommand{\GcpRepairWithPct}{99.5}
\newcommand{\GcpRepairWithoutPct}{87.6}

\newcommand{\HeavyMacroRFive}{94.23}

\newcommand{\HeavyPairedThreeHMacroAGFive}{86.33}

\newcommand{\HeavyPairedThreeHMacroRFive}{94.42}
\newcommand{\HeavyPairedThreeHMacroTok}{28.2K}

\newcommand{\HopFourFlatAG}{0.00}

\newcommand{\HybMacroRFive}{69.88}

\newcommand{\LatFtsMean}{157.6}
\newcommand{\LatFtsMed}{149.2}
\newcommand{\LatFtsPnf}{237.0}
\newcommand{\LatHybMean}{260.9}
\newcommand{\LatHybMed}{257.4}
\newcommand{\LatHybPnf}{287.5}
\newcommand{\LatLightFullMean}{5561.3}
\newcommand{\LatLightFullMed}{5623.0}
\newcommand{\LatLightFullPnf}{7983.2}
\newcommand{\LatLnrMean}{646.8}
\newcommand{\LatLnrMed}{634.1}
\newcommand{\LatLnrPnf}{735.3}
\newcommand{\LatVecMean}{27.4}
\newcommand{\LatVecMed}{26.2}
\newcommand{\LatVecPnf}{34.2}

\newcommand{\LightMacroRFive}{87.32}

\newcommand{\LinRagDeltaLnrHeld}{15.80}
\newcommand{\LinRagDeltaLnrMacro}{15.82}

\newcommand{\LinRagMacroRFive}{67.59}

\newcommand{\LinRagPvalLnrMacro}{0.0001}
\newcommand{\LinRagRrDeltaAG}{16.33}
\newcommand{\LinRagRrDeltaLight}{10.44}
\newcommand{\LinRagRrHeldDeltaLight}{7.33}
\newcommand{\LinRagRrHeldPvalLight}{0.0004}

\newcommand{\LinRagRrLightPairedRFive}{86.39}

\newcommand{\LinRagRrMacroRFive}{75.94}

\newcommand{\LinRagRrPvalLight}{0.0001}

\newcommand{\LinRagTotalVecsK}{295.7}

\newcommand{\LinRagVecRatio}{10.7}

\newcommand{\LnrMacroRFive}{83.49}

\newcommand{\MHFullFlatADten}{24.75}

\newcommand{\MHFullFlatHitsFour}{54.06}
\newcommand{\MHFullFlatHitsTen}{74.24}

\newcommand{\MHFullFlatMAP}{23.82}
\newcommand{\MHFullFlatSFfour}{53.39}
\newcommand{\MHFullFlatSFten}{73.79}

\newcommand{\MHFullFlatUniqFour}{2.18}

\newcommand{\MHFullHybADten}{41.15}

\newcommand{\MHFullHybHitsFour}{77.87}
\newcommand{\MHFullHybHitsTen}{90.51}

\newcommand{\MHFullHybMAP}{44.21}
\newcommand{\MHFullHybSFfour}{77.87}
\newcommand{\MHFullHybSFten}{90.47}

\newcommand{\MHFullLightADten}{57.83}

\newcommand{\MHFullLightHitsFour}{82.66}
\newcommand{\MHFullLightHitsTen}{92.24}

\newcommand{\MHFullLightMAP}{46.16}
\newcommand{\MHFullLightSFfour}{82.66}
\newcommand{\MHFullLightSFten}{92.24}

\newcommand{\MHFullLightUniqFour}{2.91}
\newcommand{\MHFullLnrADten}{47.98}

\newcommand{\MHFullLnrHitsFour}{64.52}
\newcommand{\MHFullLnrHitsTen}{80.44}

\newcommand{\MHFullLnrMAP}{30.33}
\newcommand{\MHFullLnrSFfour}{64.48}
\newcommand{\MHFullLnrSFten}{80.40}

\newcommand{\MHFullTreeADten}{16.76}

\newcommand{\MHFullTreeFiftyADten}{13.84}
\newcommand{\MHFullTreeHitsFour}{51.22}
\newcommand{\MHFullTreeHitsTen}{69.76}

\newcommand{\MHFullTreeMAP}{21.46}
\newcommand{\MHFullTreeSFfour}{50.69}
\newcommand{\MHFullTreeSFten}{69.18}

\newcommand{\MHFullTreeUniqFour}{1.81}
\newcommand{\MHHeavyADten}{69.00}
\newcommand{\MHHeavyHitsFour}{93.00}
\newcommand{\MHHeavyHitsTen}{96.33}
\newcommand{\MHHeavyMAP}{61.21}
\newcommand{\MHHeavyRds}{2.72}
\newcommand{\MHHeavySFfour}{93.00}
\newcommand{\MHHeavySFten}{96.33}

\newcommand{\MHLightADten}{57.00}
\newcommand{\MHLightSFfour}{84.33}

\newcommand{\PgHundKMedMs}{209.8}

\newcommand{\PgMhElevenGinMs}{52.8}
\newcommand{\PgMhElevenHnswMs}{68.1}

\newcommand{\PgMhElevenLightSec}{3.16}
\newcommand{\PgMhElevenRFive}{57.22}
\newcommand{\PgMhHundKGinMs}{379.4}
\newcommand{\PgMhHundKHnswMs}{656.0}

\newcommand{\PgMhHundKLightSec}{4.93}
\newcommand{\PgMhHundKRFive}{51.67}
\newcommand{\PgMhScaleRatio}{1.56}
\newcommand{\PgMhThirtyFourGinMs}{109.5}
\newcommand{\PgMhThirtyFourHnswMs}{327.7}

\newcommand{\PgMhThirtyFourLightSec}{3.58}
\newcommand{\PgMhThirtyFourRFive}{58.06}

\newcommand{\PvalHeavyVsSameLLMThinkAGFive}{0.0187}
\newcommand{\PvalHeavyVsSameLLMThinkFOne}{0.7664}

\newcommand{\PvalHeavyVsSameLLMThinkRFive}{0.0032}

\newcommand{\QCostHeavyFiftyK}{431.61}
\newcommand{\QCostHeavyFiveH}{4.32}
\newcommand{\QCostHeavyFiveK}{43.16}
\newcommand{\QCostHeavyHund}{0.86}
\newcommand{\QCostHeavyHundK}{863.22}
\newcommand{\QCostHeavyOneK}{8.63}
\newcommand{\QCostHeavyTenK}{86.32}
\newcommand{\QCostHeavyTwoK}{17.26}
\newcommand{\QCostLightFiftyK}{10.60}
\newcommand{\QCostLightFiveH}{0.11}
\newcommand{\QCostLightFiveK}{1.06}
\newcommand{\QCostLightHund}{0.03}
\newcommand{\QCostLightHundK}{21.20}
\newcommand{\QCostLightOneK}{0.21}
\newcommand{\QCostLightTenK}{2.12}
\newcommand{\QCostLightTwoK}{0.42}
\newcommand{\QCostRoutedFiftyK}{212.33}
\newcommand{\QCostRoutedFiveH}{2.12}
\newcommand{\QCostRoutedFiveK}{21.23}
\newcommand{\QCostRoutedHund}{0.42}
\newcommand{\QCostRoutedHundK}{424.66}
\newcommand{\QCostRoutedOneK}{4.25}
\newcommand{\QCostRoutedTenK}{42.47}
\newcommand{\QCostRoutedTwoK}{8.49}

\newcommand{\QFlatHpFOne}{73.03}
\newcommand{\QFlatHpRFive}{88.25}
\newcommand{\QFlatHpRTwo}{73.85}

\newcommand{\QFlatMacroEM}{50.07}
\newcommand{\QFlatMacroFOne}{58.99}
\newcommand{\QFlatMacroRFive}{74.09}

\newcommand{\QFlatMacroRTwo}{61.62}
\newcommand{\QFlatMuEM}{37.00}
\newcommand{\QFlatMuFOne}{47.00}
\newcommand{\QFlatMuRFive}{61.08}
\newcommand{\QFlatMuRTwo}{45.92}

\newcommand{\QFlatTwFOne}{56.94}
\newcommand{\QFlatTwRFive}{72.95}
\newcommand{\QFlatTwRTwo}{65.10}
\newcommand{\QGainHeavyMuVsHippoRFive}{11.23}
\newcommand{\QGainLightEM}{9.50}
\newcommand{\QGainLightFOne}{10.46}
\newcommand{\QGainLightOverFlatRFive}{13.89}
\newcommand{\QGainLightVsHippoFOne}{4.45}
\newcommand{\QGainLightVsHippoRFive}{0.88}

\newcommand{\QHeavyHpFOne}{79.17}
\newcommand{\QHeavyHpMedSec}{45.5}
\newcommand{\QHeavyHpRFive}{99.25}
\newcommand{\QHeavyHpRTwo}{92.94}
\newcommand{\QHeavyHpRds}{2.81}
\newcommand{\QHeavyHpTok}{24.6K}

\newcommand{\QHeavyMacroEM}{62.11}
\newcommand{\QHeavyMacroExprs}{7.04}
\newcommand{\QHeavyMacroFOne}{74.06}
\newcommand{\QHeavyMacroMedSec}{64.5}
\newcommand{\QHeavyMacroRFive}{94.98}
\newcommand{\QHeavyMacroRTwo}{80.70}
\newcommand{\QHeavyMacroRds}{3.35}
\newcommand{\QHeavyMacroTok}{34.5K}

\newcommand{\QHeavyMuEM}{52.99}
\newcommand{\QHeavyMuFOne}{64.59}
\newcommand{\QHeavyMuMedSec}{88.2}
\newcommand{\QHeavyMuRFive}{85.93}
\newcommand{\QHeavyMuRTwo}{65.07}
\newcommand{\QHeavyMuRds}{4.11}
\newcommand{\QHeavyMuTok}{48.5K}

\newcommand{\QHeavyTwFOne}{78.41}
\newcommand{\QHeavyTwMedSec}{59.8}
\newcommand{\QHeavyTwRFive}{99.77}
\newcommand{\QHeavyTwRTwo}{84.08}
\newcommand{\QHeavyTwRds}{3.13}
\newcommand{\QHeavyTwTok}{30.6K}
\newcommand{\QHeldFlatMacroRFive}{74.09}
\newcommand{\QHeldLightMacroRFive}{87.93}
\newcommand{\QHopFourFlatAG}{0.60}
\newcommand{\QHopFourFlatEM}{21.69}
\newcommand{\QHopFourFlatFOne}{31.87}
\newcommand{\QHopFourFlatRFive}{35.54}
\newcommand{\QHopFourHeavyAG}{26.32}
\newcommand{\QHopFourHeavyEM}{42.11}
\newcommand{\QHopFourHeavyFOne}{51.06}
\newcommand{\QHopFourHeavyRFive}{70.18}
\newcommand{\QHopFourLightAG}{1.81}
\newcommand{\QHopFourLightBAG}{2.41}
\newcommand{\QHopFourLightBEM}{22.89}
\newcommand{\QHopFourLightBFOne}{34.40}
\newcommand{\QHopFourLightBRFive}{45.18}
\newcommand{\QHopFourLightEM}{22.29}
\newcommand{\QHopFourLightFOne}{33.06}
\newcommand{\QHopFourLightRFive}{45.48}
\newcommand{\QHopThreeFlatAG}{7.59}
\newcommand{\QHopThreeFlatEM}{36.71}
\newcommand{\QHopThreeFlatFOne}{47.69}
\newcommand{\QHopThreeFlatRFive}{56.12}
\newcommand{\QHopThreeHeavyAG}{52.58}
\newcommand{\QHopThreeHeavyEM}{49.48}
\newcommand{\QHopThreeHeavyFOne}{61.73}
\newcommand{\QHopThreeHeavyRFive}{82.48}
\newcommand{\QHopThreeLightAG}{24.68}
\newcommand{\QHopThreeLightBAG}{23.42}
\newcommand{\QHopThreeLightBEM}{43.67}
\newcommand{\QHopThreeLightBFOne}{54.48}
\newcommand{\QHopThreeLightBRFive}{66.98}
\newcommand{\QHopThreeLightEM}{41.46}
\newcommand{\QHopThreeLightFOne}{53.23}
\newcommand{\QHopThreeLightRFive}{67.72}
\newcommand{\QHopTwoFlatAG}{47.10}
\newcommand{\QHopTwoFlatEM}{42.08}
\newcommand{\QHopTwoFlatFOne}{51.43}
\newcommand{\QHopTwoFlatRFive}{72.30}
\newcommand{\QHopTwoHeavyAG}{87.22}
\newcommand{\QHopTwoHeavyEM}{58.33}
\newcommand{\QHopTwoHeavyFOne}{70.41}
\newcommand{\QHopTwoHeavyRFive}{92.78}
\newcommand{\QHopTwoLightAG}{66.60}
\newcommand{\QHopTwoLightBAG}{69.31}
\newcommand{\QHopTwoLightBEM}{52.51}
\newcommand{\QHopTwoLightBFOne}{61.94}
\newcommand{\QHopTwoLightBRFive}{83.78}
\newcommand{\QHopTwoLightEM}{52.12}
\newcommand{\QHopTwoLightFOne}{61.36}
\newcommand{\QHopTwoLightRFive}{82.24}

\newcommand{\QLightHpFOne}{80.04}
\newcommand{\QLightHpRFive}{96.90}
\newcommand{\QLightHpRTwo}{86.75}

\newcommand{\QLightMacroEM}{59.57}
\newcommand{\QLightMacroFOne}{69.45}
\newcommand{\QLightMacroRFive}{87.98}

\newcommand{\QLightMacroRTwo}{70.33}

\newcommand{\QLightMuEM}{43.80}
\newcommand{\QLightMuFOne}{54.09}
\newcommand{\QLightMuRFive}{71.55}
\newcommand{\QLightMuRTwo}{50.67}
\newcommand{\QLightQATok}{0.8K}

\newcommand{\QLightTwFOne}{74.21}
\newcommand{\QLightTwRFive}{95.50}
\newcommand{\QLightTwRTwo}{73.58}

\newcommand{\QPvalMuFOne}{0.0001}
\newcommand{\QPvalMuRFive}{0.0001}

\newcommand{\QRoutEightyDual}{91.65}

\newcommand{\QRoutEightyRFive}{94.28}

\newcommand{\QRoutFiftyDual}{91.09}

\newcommand{\QRoutFiftyRFive}{93.31}

\newcommand{\QRoutFortyDual}{90.62}

\newcommand{\QRoutFortyHpFOne}{80.62}
\newcommand{\QRoutFortyHpRFive}{98.35}
\newcommand{\QRoutFortyMacroEM}{61.41}
\newcommand{\QRoutFortyMacroFOne}{71.88}
\newcommand{\QRoutFortyMacroRFive}{92.54}
\newcommand{\QRoutFortyMacroTok}{17.0K}

\newcommand{\QRoutFortyMuEscFour}{91.2}

\newcommand{\QRoutFortyMuEscTwo}{56.1}
\newcommand{\QRoutFortyMuFOne}{62.23}
\newcommand{\QRoutFortyMuRFive}{82.64}
\newcommand{\QRoutFortyRFive}{92.54}

\newcommand{\QRoutFortyTwFOne}{72.79}
\newcommand{\QRoutFortyTwRFive}{96.62}
\newcommand{\QRoutGlobFortyHpEsc}{28.8}
\newcommand{\QRoutGlobFortyMuEsc}{71.3}
\newcommand{\QRoutGlobFortyTwEsc}{19.8}
\newcommand{\QRoutHundDual}{92.07}

\newcommand{\QRoutHundRFive}{94.98}

\newcommand{\QRoutQuantFortyRFive}{91.29}
\newcommand{\QRoutSixtyDual}{91.40}

\newcommand{\QRoutSixtyRFive}{93.80}

\newcommand{\QRoutTauForty}{0.74}

\newcommand{\QRoutTenDual}{88.97}

\newcommand{\QRoutTenRFive}{89.67}

\newcommand{\QRoutThirtyDual}{90.08}

\newcommand{\QRoutThirtyRFive}{91.76}

\newcommand{\QRoutTwentyDual}{89.72}

\newcommand{\QRoutTwentyRFive}{90.95}

\newcommand{\QRoutZeroDual}{87.68}

\newcommand{\QRoutZeroRFive}{87.68}

\newcommand{\QWorldBDeltaFOne}{0.92}
\newcommand{\QWorldBDeltaRFive}{0.52}

\newcommand{\QWorldBMuEM}{44.80}
\newcommand{\QWorldBMuFOne}{55.01}
\newcommand{\QWorldBMuRFive}{72.07}

\newcommand{\QWorldBPvalFOne}{0.3171}
\newcommand{\QWorldBPvalRFive}{0.2192}

\newcommand{\SameLLMThinkMacroAGFive}{82.33}

\newcommand{\SameLLMThinkMacroRFive}{91.94}

\newcommand{\SameLLMThinkMacroTok}{8.4K}

\newcommand{\SensBaseRFive}{81.94}

\newcommand{\SensGraphBand}{0.86}
\newcommand{\SensGraphMax}{82.61}
\newcommand{\SensGraphMin}{81.75}

\newcommand{\SensSpread}{2.25}

\newcommand{\SqHundKMedMs}{8179.6}

\newcommand{\StepHopOneMacroRFive}{69.85}

\newcommand{\StepHopTwoUngMacroRFive}{80.89}

\newcommand{\VThirMinHopTwoMacroRFive}{86.08}

\newcommand{\VThirMinHopTwoMacroRTwo}{65.81}

\newcommand{\VThirMinHopTwoPval}{0.9879}
\newcommand{\VThirMinHopTwoRTwoDrop}{1.16}

\newcommand{\VThirProvDeltaAGFive}{9.67}
\newcommand{\VThirProvDeltaRFive}{4.75}
\newcommand{\VThirProvHeldDeltaAGFive}{10.67}
\newcommand{\VThirProvHeldDeltaRFive}{5.28}

\newcommand{\VThirProvHeldPvalRFive}{0.0001}
\newcommand{\VThirProvOffAGBar}{60.3}
\newcommand{\VThirProvOffHpBar}{96.0}
\newcommand{\VThirProvOffHpRFive}{96.00}
\newcommand{\VThirProvOffMacBar}{81.3}
\newcommand{\VThirProvOffMacroAGFive}{60.33}
\newcommand{\VThirProvOffMacroRFive}{81.33}

\newcommand{\VThirProvOffMuBar}{63.2}
\newcommand{\VThirProvOffMuRFive}{63.25}
\newcommand{\VThirProvOffTwBar}{84.8}
\newcommand{\VThirProvOffTwRFive}{84.75}
\newcommand{\VThirProvOnAGBar}{70.0}
\newcommand{\VThirProvOnHpBar}{98.0}
\newcommand{\VThirProvOnHpRFive}{98.00}
\newcommand{\VThirProvOnMacBar}{86.1}
\newcommand{\VThirProvOnMacroAGFive}{70.00}
\newcommand{\VThirProvOnMacroRFive}{86.08}

\newcommand{\VThirProvOnMacroRTwo}{66.97}
\newcommand{\VThirProvOnMuBar}{66.2}
\newcommand{\VThirProvOnMuRFive}{66.25}
\newcommand{\VThirProvOnTwBar}{94.0}
\newcommand{\VThirProvOnTwRFive}{94.00}
\newcommand{\VThirProvPvalAGFive}{0.0001}
\newcommand{\VThirProvPvalRFive}{0.0001}

\newcommand{\VThirPrunNoHopOneMacroRFive}{86.31}

\newcommand{\VThirPrunNoHopOnePval}{0.6037}

\newcommand{\VThirStFiveMacroRFive}{83.30}

\newcommand{\VThirStFiveMuRFive}{62.70}

\newcommand{\VThirStSevenMacroRFive}{83.41}

\newcommand{\VThirStSixMacroRFive}{83.46}

\newcommand{\VThirStageSevenToEightAGDelta}{6.47}
\newcommand{\VThirStageSevenToEightDelta}{3.91}
\newcommand{\VThirStageSevenToEightPval}{0.0001}

\begin{document}
\bstctlcite{IEEEexample:BSTcontrol}

\title{Ontology-RAG: Zero-LLM-Index Subject--Document Ontologies and Receiver-Typed \texttt{VirtualSet} Traversal for Multi-Hop Reasoning}

\author{Qunhui~Zhang%
\IEEEcompsocitemizethanks{\IEEEcompsocthanksitem Q.~Zhang is with the School of Software, Shanghai Jiao Tong University, 800 Dongchuan Road, Shanghai 200240, China.\protect\\
E-mail: will\_zhang@sjtu.edu.cn}%
}

\markboth{IEEE TRANSACTIONS ON KNOWLEDGE AND DATA ENGINEERING}%
{Zhang: Ontology-RAG: Zero-LLM-Index Subject--Document Ontologies and Receiver-Typed VirtualSet Traversal}

\IEEEtitleabstractindextext{%
\begin{abstract}
Multi-hop retrieval-augmented generation (RAG) must bridge evidence across documents without prohibitive offline LLM indexing costs. Flat chunk retrieval misses unstated intermediate entities, OpenIE-based Graph-RAG requires tens of thousands of offline LLM calls, parent-boosted containment trees amplify sibling chunks from one document, and standard cross-encoders demote second-hop passages that share no surface entity with the query. We present \textbf{Ontology-RAG}, a two-mode retrieval architecture built on an executable subject--document ontology and receiver-typed \texttt{VirtualSet} query algebra. With zero offline LLM calls, raw repositories compile into a 12-definition ontology whose sentence-scoped \texttt{SubjectMention} incidences raise complete gold-chain connectivity to 88.1\%, 69.1\%, and 88.9\% on MuSiQue, 2WikiMultiHopQA, and HotpotQA. Over this schema, \textbf{Light Mode} executes one shared \texttt{VirtualSet} expression with zero query LLM calls via residual-gated bipartite expansion and edge-sentence provenance reranking, while \textbf{Heavy Mode} performs multi-round agentic traversal validated before SQL execution by receiver-preserving self-type (\texttt{\textasciitilde this}) checks. Across 3,000 Wikipedia queries with \texttt{Qwen3-Embedding-8B} (1024d) and a 568M cross-encoder, zero-LLM Light Mode reaches \QLightMacroRFive\% macro Recall@5 (+\QGainLightOverFlatRFive~pp over matched flat dense, $p{=}\QPvalMuRFive$) and \QLightMacroFOne\ controlled Reader F1 (+\QGainLightFOne\ F1), exceeding published 70B+7B HippoRAG~2 and multi-round IRCoT+LinearRAG reference marks under this zero-LLM stack, while Heavy Mode reaches \QHeavyMacroRFive\% Recall@5 and \QHeavyMacroFOne\ F1 (1,000 queries). Under matched 109M backbones, Light Mode beats \texttt{LinearRAG} by +\LinRagDeltaLnrMacro~pp without reranking ($p{=}\LinRagPvalLnrMacro$) and +\LinRagRrDeltaLight~pp with matched 568M reranking ($p{=}\LinRagRrPvalLight$) using \LinRagVecRatio$\times$ fewer index vectors; a paired MuSiQue ablation shows zero-LLM indexing captures 99.3\% of a 10.3M-token LLM-enriched index ($p{=}\QWorldBPvalRFive$), and on 2,255 MultiHop-RAG news queries Light Mode reaches \MHFullLightHitsFour\% \texttt{Hits@4}.
\end{abstract}

}

\maketitle
\IEEEdisplaynontitleabstractindextext
\IEEEpeerreviewmaketitle

\IEEEraisesectionheading{\section{Introduction}\label{sec:intro}}

\IEEEPARstart{R}{etrieval-augmented} generation (RAG) grounds large language models (LLMs) in external document repositories by retrieving supporting passages prior to answer synthesis~\cite{lewis2020rag,karpukhin2020dpr,gao2023hyde}. While single-step dense retrieval performs well when one self-contained passage answers a query, scientific, enterprise, and encyclopedic workloads routinely demand \emph{multi-hop reasoning}: aggregating comparative or temporal facts across disparate sources, or resolving sequential chains of unstated intermediate bridge entities~\cite{trivedi2022musique,ho2020twowiki,tang2024multihoprag,pan2024unifying}.

Existing multi-hop RAG architectures face four recurring bottlenecks:
\begin{enumerate}
  \item \textbf{Topological blindness in flat chunk retrieval.} Standard RAG indexes isolated chunks in a single vector space~\cite{karpukhin2020dpr,xiao2023bge,chen2024bgem3,zhang2025qwen3embedding}, severing document hierarchy and cross-document entity links. On cross-source queries in MultiHop-RAG~\cite{tang2024multihoprag}, flat dense retrieval captures the lexically dominant entity while missing its counterpart; on 4-hop MuSiQue chains~\cite{trivedi2022musique}, where bridge entities in hops 2--4 never appear in the question, flat dense retrieval achieves only \textbf{\QHopFourFlatAG\%} complete-chain recall (\texttt{AllGold@5}) even with an 8B foundation embedder (\HopFourFlatAG\% with a 109M encoder).
  \item \textbf{Sibling monopolization in parent-boosted hierarchies.} Organizing chunks into a containment tree (\texttt{Folder} $\to$ \texttt{Document} $\to$ \texttt{Chunk}) and linearly adding parent-document similarity onto child chunks can degrade multi-document recall below flat retrieval (Observation~\ref{obs:monopolization}): without lateral cross-document edges and per-document diversity control, sibling chunks of a dominant parent document crowd out complementary evidence documents in the top-$K$ window.
  \item \textbf{Offline LLM indexing overhead in OpenIE Graph-RAG.} OpenIE Graph-RAG systems---including GraphRAG~\cite{edge2024graphrag}, LightRAG~\cite{guo2024lightrag}, HippoRAG~\cite{gutierrez2024hipporag}, HippoRAG~2~\cite{gutierrez2025hipporag2}, SubgraphRAG~\cite{li2025subgraphrag}, and HopRAG~\cite{liu2025hoprag}---invoke an offline LLM across every passage (e.g., 27,586 Llama-3.3-70B calls across three Wikipedia benchmarks, paired with a 7B dense encoder~\cite{lee2025nvembed}). Recent relation-free zero-LLM graph indexes such as LinearRAG~\cite{zhuang2025linearrag} avoid offline LLM extraction via entity--sentence--passage co-occurrence and Personalized PageRank (PPR), but still embed every sentence and entity separately and lack query-residual gating or cross-encoder provenance conditioning for unstated multi-hop bridges. Conversely, simple document-level title wikilinks connect only \textbf{15.0\%} of complete gold chains on MuSiQue (18.5\% with multi-channel document links).
  \item \textbf{Cross-encoder hidden-bridge inversion.} Appending a standard pairwise cross-encoder $f_{\mathrm{CE}}(q, c)$~\cite{nogueira2019passage} onto graph-expanded candidates can harm sequential multi-hop chains: when a second-hop gold passage $c_t$ addresses an unstated bridge entity $u^* \notin \mathrm{Tokens}(q)$, unconditioned cross-attention favors single-hop distractors that share a surface entity with $q$ (Observation~\ref{obs:prov-rerank}).
\end{enumerate}

We address these bottlenecks with \textbf{Ontology-RAG}, a two-mode multi-hop retrieval architecture built on four reusable principles---zero-LLM subject--document indexing, orthogonal residual graph gating, edge-sentence provenance reranking, and compile-time typed query validation---executed inside Entitir's \texttt{OntologyWorld} and receiver-typed \texttt{Outline} \texttt{VirtualSet} runtime. Building upon the underlying Generic Constraints Projection (GCP) self-type checker~\cite{zhang2026gcp} and \texttt{VirtualSet} query engine~\cite{zhang2026qrc}, \emph{this paper} introduces the RAG-specific ontology model, multi-hop algebraic retrieval operators, and unified Light/Heavy/Router execution pipeline. At indexing time, Ontology-RAG compiles raw corpora with \textbf{zero offline LLM calls} into a normalized 12-definition ontology linking folders, documents, chunks, and sub-chunk \texttt{Subject} entities through sentence-scoped \texttt{SubjectMention} incidences. Separating canonical defining passages (\texttt{PRIMARY}, $\text{salience} \ge 1.9$) from in-prose mentions (\texttt{EXPLICIT}) raises complete gold-chain connectivity from 15.0\% to \textbf{88.1\%} on MuSiQue, \textbf{69.1\%} on 2WikiMultiHopQA, and \textbf{88.9\%} on HotpotQA while requiring embeddings only on chunk passages (not separate sentence or entity vector stores).

At query time, retrieval executes as composable, receiver-preserving \texttt{VirtualSet} pipelines combining relational SQL/vector pushdown, batched foreign-key hydration, and lazy provenance streams (Section~\ref{sec:model}). Over this single representation, Ontology-RAG exposes two modes:
\begin{itemize}
  \item \textbf{Light Mode (0 indexing LLM, 0 query LLM):} Evaluates one shared \texttt{VirtualSet} expression across all four benchmarks (Listing~\ref{lst:light-seed}): hybrid dense, lexical, and subject seeding with Pass-1 cross-encoder verification, 2--3-hop bipartite entity and lateral document expansion gated by uncovered query residuals, diversity-aware \texttt{mmr}, and Pass-2 provenance-conditioned \texttt{rerank} (\texttt{bge-reranker-v2-m3}, 568M) + \texttt{diversify}.
  \item \textbf{Heavy Mode (0 indexing LLM, multi-round typed traversal):} A planner LLM (\texttt{deepseek-v4.1-flash}, temperature $0.0$) executes up to $B{=}5$ rounds of \texttt{VirtualSet} queries over the introspected schema, checked prior to database execution by static GCP self-type validation. A zero-oracle confidence router (\texttt{auto}/\texttt{dual}) trades off Light and Heavy execution budgets under a single global threshold.
\end{itemize}

Our contributions are fourfold:
\begin{itemize}
  \item \textbf{Problem taxonomy, failure analyses, and zero-LLM 12-definition ontology.} We distinguish explicit multi-clause from sequential hidden-bridge retrieval, formulate the sibling-monopolization (Observation~\ref{obs:monopolization}) and hidden-bridge cross-encoder inversion (Observation~\ref{obs:prov-rerank}) conditions, and compile four multi-hop benchmarks into a unified 12-definition ontology (\textbf{793,490} tuples) with zero offline LLM calls.
  \item \textbf{Residual-gated bipartite propagation and provenance-carrying reranking.} We extend receiver-preserving \texttt{VirtualSet} pipelines with orthogonal vector/lexical residual gating (\texttt{nearest\_residual}, \texttt{fts\_residual}, \texttt{gate}) and edge-specific bridging-sentence propagation into \texttt{rerank}, mitigating hidden-bridge demotion directly inside the query runtime.
  \item \textbf{Zero-LLM Light Mode SOTA and matched-backbone validation.} With pluggable \texttt{Qwen3-Embedding-8B} (1024d)~\cite{zhang2025qwen3embedding} + 568M \texttt{bge-reranker-v2-m3} across 3,000 Wikipedia queries, zero-LLM Light Mode reaches \textbf{\QLightMacroRFive\%} macro R@5 (\QHeldLightMacroRFive\% held-out 2,850; \textbf{+\QGainLightOverFlatRFive~pp} over matched \texttt{Flat Dense}, $p{=}\QPvalMuRFive$) and \textbf{\QLightMacroFOne\ F1 (\QLightMacroEM\% EM)} in controlled Reader QA (+\QGainLightFOne\ F1), exceeding published 70B+7B \texttt{HippoRAG~2} and \texttt{IRCoT+LinearRAG} reference marks at zero LLM calls (noting encoder/reranker/reader differences), while capturing 99.3\% of a 10.3M-token LLM-enriched MuSiQue world ($p{=}\QWorldBPvalRFive$). Under identical 109M vectors, Light Mode beats matched \texttt{LinearRAG} by \textbf{+\LinRagDeltaLnrMacro~pp} without reranking ($p{=}\LinRagPvalLnrMacro$, \LinRagVecRatio$\times$ fewer vectors) and \textbf{+\LinRagRrDeltaLight~pp} with matched 568M reranking ($p{=}\LinRagRrPvalLight$), retaining \LightMacroRFive\% R@5 (+\GainLightOverFlatRrRFive~pp over \texttt{Flat+Rerank}). On 2,255 MultiHop-RAG news queries, Light Mode reaches \textbf{\MHFullLightHitsFour\%} \texttt{Hits@4} vs.\ \FairHrdHitsFour\% for matched ontology-free \texttt{Hybrid+Rerank+Div.} ($p{=}\FairHrdPvalHitsFour$; Light leads \texttt{Hits@10} $p{=}\FairHrdPvalHitsTen$, \texttt{HRD} leads \texttt{AD@10} $p{=}\FairHrdPvalADten$).
  \item \textbf{Heavy Mode, controlled ablations, and reproducible artifact.} Heavy Mode reaches \textbf{\QHeavyMacroRFive\%} R@5 (\textbf{\QHeavyMacroFOne\ F1}, \QHeavyMacroEM\% EM) across 1,000 Wikipedia queries (\textbf{\QHeavyMuRFive\%} R@5 / \QHeavyMuFOne\ F1 on MuSiQue) and \textbf{\MHHeavyHitsFour\%} \texttt{Hits@4} on MultiHop-RAG ($n{=}300$), while a single global confidence router ($\tau{=}\QRoutTauForty$, 40\% budget) attains \textbf{\QRoutFortyMacroRFive\%} R@5 (\QRoutFortyMacroFOne\ F1). Controlled same-LLM ablations ($n{=}300$) confirm Heavy Mode beats a thinking-enabled ontology-free agent (+\GainHeavyOverSameLLMThinkRFive~pp R@5, $p{=}\PvalHeavyVsSameLLMThinkRFive$). We also report direct $\Delta_{\mathrm{ent}}$ logit audits, $\pm 20\%$ sensitivity, pruning, live 100K-chunk (2.76M-tuple) PostgreSQL HNSW+GIN join scaling (\PgMhScaleRatio$\times$ at $8.6\times$ scale), and a verifiable artifact.
\end{itemize}

The remainder of this paper covers related work (Section~\ref{sec:related}), the ontology model and \texttt{VirtualSet} execution semantics (Section~\ref{sec:model}), Light/Heavy retrieval and routing (Section~\ref{sec:method}), experimental evaluation (Section~\ref{sec:eval}), and limitations and conclusions (Section~\ref{sec:conclusion}).

\section{Related Work}
\label{sec:related}

\subsection{Dense, Cross-Encoder Reranked, and Agentic Multi-Hop RAG}
Dense retrieval encodes passages and queries into shared or late-interaction vector spaces such as DPR~\cite{karpukhin2020dpr}, Contriever~\cite{izacard2022contriever}, ColBERTv2~\cite{santhanam2022colbertv2}, BGE~\cite{xiao2023bge}, BGE-M3~\cite{chen2024bgem3}, and 7B decoder-backed embedders such as NV-Embed-v2~\cite{lee2025nvembed}, frequently paired with neural cross-encoder rerankers~\cite{nogueira2019passage} or LLM listwise rerankers such as RankGPT~\cite{sun2023rankgpt}. Query-rewriting, metadata-filtering, and corrective pipelines---including HyDE~\cite{gao2023hyde}, CRAG~\cite{yan2024crag}, \texttt{Multi-Meta-RAG}~\cite{poliakov2024multimetarag}, and query decomposition with reranking (\texttt{QD+RR})~\cite{ammann2025qdrr}---transform the surface question or extract database filters prior to retrieval. On MultiHop-RAG~\cite{tang2024multihoprag}, \texttt{QD+RR} improves Hits@4 from 66.25\% to 76.30\% at an online LLM latency of 18.9~s/query, while \texttt{Multi-Meta-RAG} prompts an online LLM to extract publisher/date filters followed by \texttt{bge-reranker-large} reranking, reaching 76.72\% Hits@4 (\texttt{bge-large}) and 79.20\% Hits@4 / 90.42\% Hits@10 (\texttt{voyage-02}). Both published systems require online LLM calls and still cannot predict unstated intermediate entities in hidden-bridge chains. Iterative and agentic reasoning frameworks---from IRCoT~\cite{trivedi2023ircot}, ReAct~\cite{yao2023react}, and Self-RAG~\cite{asai2024selfrag} to reasoning-trained search agents such as Search-o1~\cite{li2025searcho1} and Search-R1~\cite{jin2025searchr1}---interleave multi-step LLM generation with untyped keyword or vector search calls. While effective under generous multi-round token budgets, untyped text search lacks direct entity-incidence hops, whereas zero-LLM bi-encoders and standard cross-encoders $f_{\mathrm{CE}}(q, c)$ fail on hidden-bridge benchmarks---HotpotQA~\cite{yang2018hotpotqa}, 2WikiMultiHopQA~\cite{ho2020twowiki}, and MuSiQue~\cite{trivedi2022musique}---whenever Hop-2/Hop-3 passages share zero surface entities with $q$.

\subsection{Hierarchical Tree RAG, KG-QA, and OpenIE vs.\ Zero-LLM Graph-RAG}
Hierarchical RAG methods such as RAPTOR~\cite{sarthi2024raptor} recursively cluster and LLM-summarize leaf chunks into tree nodes pooled alongside leaves during retrieval, while StructRAG~\cite{li2025structrag} routes queries across hybrid structured views. Although effective for single-document abstraction, pure containment trees lack lateral edges across distinct documents; moreover, as analyzed in Section~\ref{sec:model}, linearly propagating parent-document scores onto child chunks induces single-document monopolization on multi-document queries.

In the knowledge-engineering literature, entity linking~\cite{shen2015entitylinking}, relational graph embeddings~\cite{wang2017kgembedding}, and subgraph-driven question answering over curated knowledge graphs~\cite{hu2018subgraphqa,pan2024unifying,zheng2025topologykg}---including recent LLM--KG reasoning methods such as Think-on-Graph~\cite{sun2024tog}, G-Retriever~\cite{he2024gretriever}, SubgraphRAG~\cite{li2025subgraphrag}, Graph-Constrained Reasoning~\cite{luo2025gcr}, KEL-GOP~\cite{li2026kelgop}, and KGFR~\cite{cui2026kgfr}---assume a pre-existing structured knowledge graph. To synthesize graphs over raw text corpora, first-generation OpenIE Graph-RAG systems prompt an LLM across every passage during indexing: on the 11,656-passage MuSiQue corpus alone, GraphRAG~\cite{edge2024graphrag} consumes 151.6M LLM indexing tokens (277~min) and LightRAG~\cite{guo2024lightrag} consumes 86.8M tokens (235~min)~\cite{gutierrez2025hipporag2}; HippoRAG~\cite{gutierrez2024hipporag} and HippoRAG~2~\cite{gutierrez2025hipporag2} pair passage-node Personalized PageRank (PPR) with a 7B embedder (\texttt{NV-Embed-v2}) and 12.2M LLM OpenIE indexing tokens (27,586 Llama-3.3-70B calls across the 3-benchmark suite), reaching 87.1\% macro-average Recall@5 across MuSiQue, 2WikiMultiHopQA, and HotpotQA; HopRAG~\cite{liu2025hoprag} similarly uses offline LLMs to synthesize pseudo-query passage edges.

Very recently, cost-efficient Graph-RAG architectures have sought to curb OpenIE indexing overhead: \texttt{LazyGraphRAG}~\cite{edge2024lazygraphrag} builds noun-phrase co-occurrence graphs and defers LLM synthesis to query time; \texttt{KET-RAG}~\cite{huang2025ketrag} restricts triple extraction to PageRank skeleton chunks; \texttt{NodeRAG}~\cite{xu2025noderag} constructs heterogeneous graphs via LLM decomposition plus $K$-core augmentation; \texttt{LinearRAG}~\cite{zhuang2025linearrag} indexes a relation-free entity--sentence--passage Tri-Graph via lightweight NER without indexing LLMs, embedding passages, sentences, and entities separately before running local semantic bridging and undirected Personalized PageRank (PPR); and \texttt{SAG2}~\cite{wu2026sag2} scores BM25-expanded candidates online with a dedicated decision model. Closest to our work is \texttt{LinearRAG}, which shares zero-LLM entity--passage bipartite indexing. Ontology-RAG differs along three concrete axes: (i)~a unified 12-definition relational--vector ontology combining folder/document hierarchy, lateral \texttt{DocumentLink}s, and salience-typed \texttt{PRIMARY}/\texttt{EXPLICIT} \texttt{SubjectMention} incidences while embedding \emph{only chunk passages} (no separate sentence or entity vector stores); (ii)~residual-gated directed propagation (\texttt{nearest\_residual}/\texttt{fts\_residual}) and edge-sentence provenance conditioning inside cross-encoder \texttt{rerank} in \emph{Light Mode}, replacing un-typed undirected PPR; and (iii)~\emph{Heavy Mode}, supporting multi-round receiver-typed agentic traversal over the same schema.

\begin{table*}[t]
\centering
\caption{Architectural comparison across multi-hop retrieval families. Ontology-RAG avoids $O(|P|)$ offline OpenIE LLM indexing (\textbf{0} tokens vs.\ 12.2M--151.6M) and supports both \textbf{Light Mode} (one shared \texttt{VirtualSet} expression, 0 query LLMs) and \textbf{Heavy Mode} (multi-round typed traversal) over the same 12-definition ontology.}
\label{tab:paradigms}
\scriptsize
\renewcommand{\arraystretch}{0.88}
\setlength{\tabcolsep}{2.6pt}
\begin{tabularx}{\textwidth}{@{}>{\raggedright\arraybackslash}Xccccccc@{}}
\toprule
Architecture family & \shortstack{Index\\LLM} & \shortstack{Query\\LLM} & \shortstack{Reranker} & \shortstack{Lateral\\links} & \shortstack{Static type\\inference} & \shortstack{Hidden\\bridges} & \shortstack{Diversity\\control} \\
\midrule
Flat Dense + Standard CE~\cite{xiao2023bge,nogueira2019passage} & \textbf{0} & \textbf{0} & $(q, c)$ & No & No & Blind & No \\
Parent-Boosted Containment Tree & \textbf{0} & \textbf{0} & No & No & No & No & Monop. \\
Collapsed Tree Summary (RAPTOR~\cite{sarthi2024raptor}) & $O(|P|)$ & \textbf{0} & No & No & No & No & None \\
Query Decomp.\ / Meta-Filter (\texttt{QD+RR}~\cite{ammann2025qdrr}, Multi-Meta-RAG~\cite{poliakov2024multimetarag}) & \textbf{0} & $1+$ & $(q_i, c)$ & No & SQL filter & Shallow & Partial \\
OpenIE + PPR (HippoRAG / 2~\cite{gutierrez2024hipporag,gutierrez2025hipporag2}) & $O(|P|)$ & 1 (NER) & No & OpenIE & No & PPR & Indirect \\
Cost-Reduced Graph-RAG (KET-RAG~\cite{huang2025ketrag}, NodeRAG~\cite{xu2025noderag}, LazyGraphRAG~\cite{edge2024lazygraphrag}) & Reduced / 0 & 1--many & No & Mixed & No & Graph & Indirect \\
Relation-Free Graph-RAG (LinearRAG~\cite{zhuang2025linearrag}) & \textbf{0} & \textbf{0} & No & Bipartite & No & 2-hop & Indirect \\
IRCoT + KG~\cite{trivedi2023ircot,gutierrez2024hipporag} & $O(|P|)$ & $3$--$8$ & No & OpenIE & No & Multi & No \\
\midrule
\textbf{Ontology-RAG Light Mode (Shared \texttt{VirtualSet} Expression)} & \textbf{0} & \textbf{0} & \textbf{Provenance \texttt{rerank}} & \textbf{Typed} & \textbf{GCP \texttt{\textasciitilde this}} & \textbf{2--3 hop} & \textbf{\texttt{mmr}+\texttt{diversify}} \\
\textbf{Ontology-RAG Heavy Mode (Agentic \texttt{VirtualSet} Traversal)} & \textbf{0} & \textbf{$\le 5$ rds} & \textbf{Optional \texttt{rerank}} & \textbf{Typed} & \textbf{GCP \texttt{\textasciitilde this} ($\le 5$ diag)} & \textbf{2--4+ hop} & \textbf{\texttt{mmr}/\texttt{diversify}} \\
\bottomrule
\end{tabularx}
\end{table*}

\subsection{Hybrid Relational-Vector Query Processing and Typed Ontology Algebras}
Modern vector data management increasingly co-optimizes nearest-neighbor search~\cite{johnson2019faiss,malkov2020hnsw,li2020annsearch,pan2024vectordbms} with relational predicates and full-text search, spanning AnalyticDB-V~\cite{wei2020analyticdbv}, PASE~\cite{yang2020pase}, Milvus~\cite{wang2021milvus}, Filtered-DiskANN~\cite{gollapudi2023filtereddiskann}, VBASE~\cite{zhang2023vbase}, ACORN~\cite{patel2024acorn}, and selectivity-adaptive relational-vector planning~\cite{chronis2025filteredvector}. Concurrently, ontology-based data access (OBDA)~\cite{gruber1993ontology,poggi2008linking,calvanese2017ontop}, language-integrated query~\cite{meijer2006linq,saito2009selftype}, constrained decoding~\cite{poesia2022synchromesh}, and Generic Constraints Projection (GCP) with structural self-type \texttt{future-this} (\texttt{\textasciitilde this}) in Entitir's \texttt{Outline} language~\cite{zhang2026gcp,zhang2026qrc} provide static receiver-preserving type checks over composed entity-set queries. To delineate scope clearly relative to those two companion preprints: \cite{zhang2026gcp} establishes the general GCP \texttt{\textasciitilde this} type system and \cite{zhang2026qrc} introduces the base \texttt{VirtualSet} relational-query runtime; \emph{this paper} builds on that substrate to contribute (i)~the zero-LLM 12-definition RAG ontology spine, (ii)~multi-hop retrieval operators (\texttt{gather}/\texttt{reweight}/\texttt{scatter}, orthogonal vector/lexical residual gating, and edge-sentence provenance reranking) together with monopolization and inversion analyses, and (iii)~the unified Light/Heavy/Router architecture evaluated across four multi-hop benchmarks (Table~\ref{tab:paradigms}).

\section{Problem Taxonomy, Tree-Monopolization Analysis, and Executable Entitir Ontology}
\label{sec:model}

\subsection{Two Structural Regimes of Multi-Hop Retrieval}
Let a document repository $\mathcal{D} = \{d_1, \dots, d_M\}$ be partitioned into contiguous passages (chunks) $\mathcal{C} = \bigcup_{d \in \mathcal{D}} \mathcal{C}(d)$ with parent mapping $\mathrm{doc}: \mathcal{C} \to \mathcal{D}$ and empirical mean document granularity $\bar{L}_{\mathrm{doc}} \triangleq |\mathcal{C}| / |\mathcal{D}|$. Given a natural-language query $q$, multi-hop retrieval seeks a top-$K$ subset $S \subseteq \mathcal{C}$ ($|S| = K$) covering the minimal gold evidence set $G_q = \{c^*_1, \dots, c^*_H\} \subseteq \mathcal{C}$ across $H \ge 2$ passages (typically spanning distinct documents $D^*_q = \{\mathrm{doc}(c^*) : c^* \in G_q\}$ with $|D^*_q| \ge 2$). Multi-hop workloads exhibit two distinct structural regimes:

\begin{definition}[Explicit Multi-Clause vs.\ Sequential Hidden-Bridge Regimes]
\label{def:paradigms}
A multi-hop query $q$ with gold evidence $G_q = \{c^*_1, \dots, c^*_H\}$ belongs to:
\begin{enumerate}
  \item \textbf{Explicit Multi-Clause Aggregation:} $q$ decomposes syntactically into sub-clauses $\{q^{(1)}, \dots, q^{(m)}\}$ such that each target document $d^* \in D^*_q$ has lexical, publisher/section, temporal, or semantic anchor terms stated in $q$ (exemplified by cross-article comparison, inference, and temporal tracking over multi-chunk news articles with $\bar{L}_{\mathrm{doc}} = 10.94$ in MultiHop-RAG~\cite{tang2024multihoprag}).
  \item \textbf{Sequential Hidden-Bridge Composition:} $G_q$ forms an ordered chain $(c^*_1 \to c^*_2 \to \dots \to c^*_H)$ in which hop $h \ge 2$ depends on an intermediate bridge entity $e_{h-1}$ disclosed inside $c^*_{h-1}$ satisfying $e_{h-1} \notin \mathrm{Tokens}(q)$ (exemplified by encyclopedic passages with $\bar{L}_{\mathrm{doc}} \in [1.00, 1.18]$ in HotpotQA~\cite{yang2018hotpotqa}, 2WikiMultiHopQA~\cite{ho2020twowiki}, and MuSiQue~\cite{trivedi2022musique}).
\end{enumerate}
\end{definition}

Definition~\ref{def:paradigms} exposes why single-mechanism retrievers break across workloads: upfront query decomposition (\texttt{QD+RR}) handles explicit multi-clause queries when an online LLM is available, yet cannot guess unstated bridge entities $e_{h-1} \notin \mathrm{Tokens}(q)$ in sequential chains; conversely, flat vector search lacks both cross-document entity bridges and per-document diversity control. An ontology-backed retriever should therefore provide a unified schema and composable operator algebra capable of serving both regimes---combining direct hybrid/rerank paths for explicit-clause queries with residual-gated entity bridges for sequential chains---without requiring separate storage engines.

\subsection{Why Linear Parent-Boosted Hierarchies Fail: Tree Monopolization}
Unlike collapsed-tree abstraction methods such as RAPTOR~\cite{sarthi2024raptor} (which require $O(|P|)$ offline LLM summarization calls), a common zero-LLM baseline organizes chunks into a strict containment tree (\texttt{Folder} $\to$ \texttt{Document} $\to$ \texttt{Chunk}) without lateral cross-document edges, scoring each chunk $c \in \mathcal{C}(d)$ via convex parent propagation:
\begin{equation}
\tilde{s}_{\alpha}(q, c) = (1 - \alpha)\,s_{\mathrm{chunk}}(q, c) + \alpha\,s_{\mathrm{doc}}(q, \mathrm{doc}(c)), \; \alpha \in (0, 1).
\label{eq:tree-score}
\end{equation}

\begin{observation}[Parent-Boosted Sibling Monopolization]
\label{obs:monopolization}
Consider a query $q$ requiring gold chunks $c^*_1 \in \mathcal{C}(d_1)$ and $c^*_2 \in \mathcal{C}(d_2)$ from distinct documents $d_1 \neq d_2$, where $|\mathcal{C}(d_1)| \ge K$ with $K$-th highest local score $s_{\mathrm{chunk}}(q, c_{1,(K)})$ in $d_1$. Let $\Delta_{\mathrm{intra}}(d_1, c^*_2) \triangleq s_{\mathrm{chunk}}(q, c^*_2) - s_{\mathrm{chunk}}(q, c_{1,(K)})$. Because every top-$K$ sibling $c_{1,(j)} \in \mathcal{C}(d_1)$ satisfies $s_{\mathrm{chunk}}(q, c_{1,(j)}) \ge s_{\mathrm{chunk}}(q, c_{1,(K)})$, linear score propagation in Eq.~\eqref{eq:tree-score} yields $\tilde{s}_{\alpha}(q, c_{1,(j)}) > \tilde{s}_{\alpha}(q, c^*_2)$ for all $1 \le j \le K$---evicting $c^*_2$ from the top-$K$ set---whenever:
\begin{equation}
s_{\mathrm{doc}}(q, d_1) - s_{\mathrm{doc}}(q, d_2) > \frac{1 - \alpha}{\alpha}\,\Delta_{\mathrm{intra}}(d_1, c^*_2).
\label{eq:monopoly-cond}
\end{equation}
Even when flat chunk retrieval ($\alpha = 0$) ranks $c^*_2$ above $d_1$'s non-gold chunks ($\Delta_{\mathrm{intra}} > 0$), parent boosting evicts $c^*_2$ as soon as the parent-document score gap exceeds $\frac{1-\alpha}{\alpha}\Delta_{\mathrm{intra}}$.
\end{observation}

Observation~\ref{obs:monopolization} motivates two architectural decisions in our ontology and operator algebra: (i)~replacing unconstrained parent-score addition with \emph{typed lateral and bipartite incidence edges} (\texttt{SubjectMention} and \texttt{DocumentLink}) gated by uncovered query residuals, and (ii)~embedding native query-coverage and per-document diversity operators (\texttt{mmr} and \texttt{diversify}) directly inside \texttt{VirtualSet}.

\subsection{The Zero-LLM 12-Definition Entitir Ontology Spine}
We represent a compiled corpus inside Entitir as an executable \texttt{OntologyWorld} $O = \langle C, F, E, K, \lambda \rangle$, where $C$ denotes entity and enumeration types, $F$ typed scalar and \texttt{Vector} attributes (with declarative embedding source bindings), $E$ navigable forward (\texttt{edge}) and reverse (\texttt{<edge}) foreign-key relations, $K$ identity keys, and $\lambda$ the relational-store mapping. Our schema design was directly motivated by a structural connectivity diagnosis on the 11,656-passage MuSiQue corpus: raw exact title-mention links connect all gold passages in only \textbf{15.0\%} of queries (85.0\% disconnected), and adding all six document-level \texttt{DocumentLink} channels raises complete-chain connectivity only to \textbf{18.5\%}, because bridge entities appear inside prose sentences rather than target titles and document-level edges cannot localize \emph{which} sentence introduces the bridge.

To resolve this bottleneck with \textbf{zero offline LLM calls}, our generic 12-definition ontology spine (Table~\ref{tab:spine}) pairs hierarchical/lateral document classes (\texttt{Folder}, \texttt{FolderLink}, \texttt{Document}, \texttt{DocumentLink}, \texttt{Chunk}) with sub-chunk \texttt{Subject} entities and sentence-scoped \texttt{SubjectMention} incidences (plus five typed enumerations, maintaining $\le 10$ declared attributes per entity class).

\begin{table*}[t]
\centering
\caption{The 12-definition Ontology-RAG schema compiled into an executable \texttt{OntologyWorld}. Every entity class satisfies a $\le 10$ declared-field bound (scalar/vector attributes plus forward foreign keys; reverse edges \texttt{<edge} compile to SQL joins).}
\label{tab:spine}
\scriptsize
\renewcommand{\arraystretch}{0.88}
\setlength{\tabcolsep}{3.2pt}
\begin{tabularx}{\textwidth}{@{}lc>{\raggedright\arraybackslash}X>{\raggedright\arraybackslash}X@{}}
\toprule
Concept / Enum & Fields & Declared scalar \& vector attributes ($F$) & Declared forward \& reverse edges ($E$) \\
\midrule
\texttt{Folder} & 7/10 & \texttt{folder\_\allowbreak key}, \texttt{name}, \texttt{folder\_\allowbreak path}, \texttt{kind}, \texttt{summary}, \texttt{folder\_\allowbreak vector} & \texttt{parent}; \texttt{<children}, \texttt{<documents}, \texttt{<outgoing\_\allowbreak folder\_\allowbreak links}, \texttt{<incoming\_\allowbreak folder\_\allowbreak links} \\
\texttt{FolderLink} & 5/10 & \texttt{link\_\allowbreak kind}, \texttt{weight}, \texttt{shared\_\allowbreak tags} & \texttt{source\_\allowbreak folder}, \texttt{target\_\allowbreak folder} \\
\texttt{Document} & 10/10 & \texttt{doc\_\allowbreak key}, \texttt{title}, \texttt{file\_\allowbreak path}, \texttt{summary}, \texttt{summary\_\allowbreak vector}, \texttt{author}, \texttt{updated\_\allowbreak date}, \texttt{updated\_\allowbreak at}, \texttt{tags} & \texttt{folder}; \texttt{<chunks}, \texttt{<outgoing\_\allowbreak doc\_\allowbreak links}, \texttt{<incoming\_\allowbreak doc\_\allowbreak links} \\
\texttt{DocumentLink} & 6/10 & \texttt{link\_\allowbreak kind}, \texttt{weight}, \texttt{shared\_\allowbreak tags}, \texttt{temporal\_\allowbreak gap\_\allowbreak days} & \texttt{source\_\allowbreak doc}, \texttt{target\_\allowbreak doc} \\
\texttt{Chunk} & 10/10 & \texttt{chunk\_\allowbreak key}, \texttt{content}, \texttt{embed\_\allowbreak text}, \texttt{chunk\_\allowbreak vector}, \texttt{chunk\_\allowbreak index}, \texttt{start\_\allowbreak char}, \texttt{end\_\allowbreak char}, \texttt{section\_\allowbreak path} & \texttt{document}, \texttt{prev\_\allowbreak chunk}; \texttt{<next\_\allowbreak chunks}, \texttt{<subject\_\allowbreak mentions} \\
\texttt{Subject} & 6/10 & \texttt{subject\_\allowbreak key}, \texttt{canonical\_\allowbreak name}, \texttt{aliases}, \texttt{kind}, \texttt{summary}, \texttt{subject\_\allowbreak vector} & \texttt{<mentions} \\
\texttt{SubjectMention} & 5/10 & \texttt{role}, \texttt{sentence\_\allowbreak idx}, \texttt{salience} & \texttt{subject}, \texttt{chunk} \\
\midrule
\multicolumn{4}{@{}p{\textwidth}@{}}{\raggedright\textbf{Enumerations (5):} \texttt{FolderKind}: \texttt{ROOT}, \texttt{CATEGORY}, \texttt{SOURCE}, \texttt{TOPIC\_\allowbreak HUB}; \texttt{FolderLinkKind}: \texttt{SHARED\_\allowbreak ENTITY\_\allowbreak HUB}, \texttt{CROSS\_\allowbreak DOMAIN\_\allowbreak TOPIC}, \texttt{CROSS\_\allowbreak REFERENCE}, \texttt{TEMPORAL\_\allowbreak CORRELATED}; \texttt{DocLinkKind}: \texttt{EXPLICIT\_\allowbreak REFERENCE}, \texttt{SHARED\_\allowbreak ENTITY}, \texttt{SAME\_\allowbreak TOPIC\_\allowbreak CROSS\_\allowbreak FOLDER}, \texttt{SAME\_\allowbreak AUTHOR\_\allowbreak TOPIC}, \texttt{TEMPORAL\_\allowbreak SEQUENCE}, \texttt{SEMANTIC\_\allowbreak COMPANION}; \texttt{SubjectKind}: \texttt{CONCEPT}, \texttt{PERSON}, \texttt{ORGANIZATION}, \texttt{LOCATION}, \texttt{PRODUCT\_\allowbreak OR\_\allowbreak SYSTEM}, \texttt{POLICY\_\allowbreak OR\_\allowbreak CLAUSE}, \texttt{EVENT}; \texttt{MentionRole}: \texttt{PRIMARY} (\texttt{salience} $= 2.0$), \texttt{EXPLICIT} ($1.0 \le \texttt{salience} \le 1.5$), \texttt{COREF} ($\texttt{salience} = 0.8$).} \\
\bottomrule
\end{tabularx}
\end{table*}

\subsubsection{Zero-LLM Deterministic World Compilation}
Given raw documents or passages, our deterministic world builder populates all seven entity tables, full-text indexes, composite B-tree foreign-key indexes, and pluggable chunk vector columns---defaulting to 1024d Matryoshka \texttt{Qwen/\allowbreak Qwen3-Embedding-8B}~\cite{zhang2025qwen3embedding} via an OpenAI-compatible \texttt{/v1/embeddings} endpoint (swappable without code changes to local 768d \texttt{BAAI/\allowbreak bge-base-en-v1.5}~\cite{xiao2023bge} for CPU-only deployments)---with \textbf{zero LLM calls} and strictly corpus-intrinsic indexing (using only raw documents without query access):
\begin{enumerate}
  \item \textbf{\texttt{Folder} hierarchy and extractive \texttt{Document.summary}:} On directory- or publisher-structured corpora (e.g., MultiHop-RAG's 65 publisher/category folders), \texttt{Folder} mirrors native categories and \texttt{Document.summary} concatenates \texttt{[Title | folder\_path | updated\_date | author | tags]} with the lead 360 characters; on flat passage collections without directory metadata (MuSiQue, 2WikiMultiHopQA, HotpotQA), passages mount under a single \texttt{ROOT} folder (\texttt{/wiki}) while \texttt{Chunk.section\_path} stores passage-title metadata.
  \item \textbf{Header-contextualized \texttt{Chunk.embed\_text}:} Multi-chunk articles prepend \texttt{[Title | Folder | Date]} and a 160-character tail of \texttt{prev\_chunk} to \texttt{Chunk.embed\_text} (single-passage encyclopedic items format \texttt{"Title: body"}), while \texttt{Chunk.content} preserves verbatim text for exact span extraction.
  \item \textbf{Deterministic \texttt{Subject} \& sentence-scoped \texttt{SubjectMention} incidences:} A rule-based extractor harvests document titles, parenthetical disambiguators, section headings, inline \texttt{Phrase (ACR)} acronym definitions, quoted identifiers, capitalized multi-token spans, and a static 60-entry nationality/demonym lexicon (e.g., \texttt{"polish"} $\mapsto$ \texttt{"Poland"}, \texttt{"soviet"} $\mapsto$ \texttt{"Soviet Union"}, shared between our Python builder and Java ingestion extractor). Mentions in a passage's title, heading, or defining lead clause receive \texttt{MentionRole::PRIMARY} ($\texttt{salience} = 2.0$), whereas prose occurrences at \texttt{sentence\_idx} receive \texttt{EXPLICIT} ($1.0$--$1.5$) or \texttt{COREF} ($0.8$) ($\texttt{salience} < 1.9$). This induces a directed 2-hop bipartite bridge $\texttt{Chunk}_{\mathrm{src}} \allowbreak\to \texttt{SubjectMention}(\texttt{salience} < 1.9) \allowbreak\to \texttt{Subject} \allowbreak\to \texttt{SubjectMention}(\texttt{PRIMARY}) \allowbreak\to \texttt{Chunk}_{\mathrm{def}}$ that raises complete gold-chain connectivity from \textbf{15.0\%} (raw titles) / \textbf{18.5\%} (\texttt{DocumentLink} only) to \textbf{88.1\%} on MuSiQue, \textbf{44.0\% $\to$ 69.1\%} on 2WikiMultiHopQA, and \textbf{60.2\% $\to$ 88.9\%} on HotpotQA.
  \item \textbf{IDF-calibrated \texttt{DocumentLink} channels:} Document-level edges $(d_a \to d_b)$ combine title/entity anchoring weighted by inverse document frequency (filtering corpus-wide hub subjects exceeding a document-frequency ceiling)
  \begin{equation}
  w_{\mathrm{ref}}(d_a, d_b) = \min\!\Big(0.95,\; \frac{1}{\log_2(\mathrm{df} + 2.2)}\Big)
  \label{eq:idf-weight}
  \end{equation}
  with intra-folder entity overlap (\texttt{SHARED\_\allowbreak ENTITY}), cross-publisher topic overlap (\texttt{SAME\_\allowbreak TOPIC\_\allowbreak CROSS\_\allowbreak FOLDER}), author continuity (\texttt{SAME\_\allowbreak AUTHOR\_\allowbreak TOPIC}), chronological succession (\texttt{TEMPORAL\_\allowbreak SEQUENCE}), and reciprocal summary neighbors (\texttt{SEMANTIC\_\allowbreak COMPANION}).
\end{enumerate}

\subsection{Entitir \texttt{Outline} Self-Type \texttt{VirtualSet} Algebra and Lazy Stream Execution}
\label{sec:sql-pushdown}

\begin{figure*}[t]
\centering
\resizebox{\textwidth}{!}{%
\begin{tikzpicture}[
  font=\scriptsize,
  box/.style={draw=black!65, rounded corners=2pt, fill=gray!6, minimum height=0.72cm, align=center, inner sep=3.5pt},
  onto/.style={draw=blue!65!black, rounded corners=2pt, fill=blue!5, minimum height=0.74cm, align=center, inner sep=4pt},
  light/.style={draw=teal!70!black, rounded corners=2pt, fill=teal!6, minimum height=0.74cm, align=center, inner sep=4pt},
  heavy/.style={draw=orange!75!black, rounded corners=2pt, fill=orange!7, minimum height=0.74cm, align=center, inner sep=4pt},
  arr/.style={-{Stealth[length=2mm]}, semithick, draw=black!75}
]
  \node[box, minimum width=2.9cm] (raw) at (-1.3, 1.22) {\textbf{Raw Repository}\\News / Wiki / Docs\\(0 LLM Indexing)};
  \node[onto, minimum width=4.9cm] (spine) at (5.0, 1.22) {\textbf{12-Definition Entitir \texttt{OntologyWorld}}\\\texttt{Folder} $\leftrightarrow$ \texttt{Document} $\leftrightarrow$ \texttt{Chunk}\\\texttt{Subject} $\leftarrow$ \texttt{SubjectMention} + Vectors};
  \node[onto, minimum width=4.2cm] (gcp) at (11.6, 1.22) {\textbf{GCP \texttt{Outline} + \texttt{\textasciitilde this} Runtime}\\Lazy SQL \& Scored-ID Streams\\SQL Pushdown + Batched FK Hydration};

  \node[light, minimum width=5.6cm] (lmode) at (1.8, -0.22) {\textbf{Light Mode (0 Query LLM)}\\Shared \texttt{Outline} \texttt{VirtualSet} Expression\\\texttt{gather}/\texttt{scatter} + Residuals + Provenance \texttt{rerank}};
  \node[heavy, minimum width=5.8cm] (hmode) at (9.8, -0.22) {\textbf{Heavy Mode ($\le 5$ Rounds)}\\Multi-Round Typed \texttt{VirtualSet} Traversal\\GCP Member-Guided Type Repair + Grounded QA};

  \node[onto, minimum width=8.8cm] (fuse) at (5.8, -1.46) {\textbf{Zero-Oracle Confidence Router (\texttt{mode="auto"}) \& Dual RRF Fusion (\texttt{mode="dual"})}\\Unified Execution Across Explicit Multi-Clause and Sequential Hidden-Bridge Workloads};

  \draw[arr] (raw.east) -- node[above=1.5pt, align=center, font=\tiny]{Deterministic\\Builder + BGE} (spine.west);
  \draw[arr] (spine.east) -- (gcp.west);
  \draw[arr] (gcp.south) -- ++(0,-0.16) -| (lmode.north);
  \draw[arr] (gcp.south) -- ++(0,-0.16) -| (hmode.north);
  \draw[arr] (lmode.south) -- ++(0,-0.16) -| ([xshift=-2.0cm]fuse.north);
  \draw[arr] (hmode.south) -- ++(0,-0.16) -| ([xshift=2.0cm]fuse.north);
\end{tikzpicture}%
}
\caption{Overview of Ontology-RAG built on Entitir's executable \texttt{OntologyWorld} and \texttt{Outline} \texttt{VirtualSet} runtime. Both \textbf{Light Mode} (shared \texttt{VirtualSet} expression across all four corpora, 0 LLM calls) and \textbf{Heavy Mode} (multi-round typed agentic traversal with GCP self-type checks) execute directly over the same 12-definition ontology.}
\label{fig:arch}
\end{figure*}

In Entitir's \texttt{Outline} query language---type-checked via Generic Constraints Projection (GCP) with structural self-type \texttt{future-this} (\texttt{\textasciitilde this})~\cite{saito2009selftype,zhang2026gcp,zhang2026qrc}---each entity table in Table~\ref{tab:spine} exposes a concrete collection type $C\langle A \rangle$ (\texttt{folders}, \texttt{documents}, \texttt{documentLinks}, \texttt{chunks}, \texttt{subjects}, \texttt{subjectMentions}) that subclasses the generic \texttt{VirtualSet<A>} interface. In GCP, declaring a \texttt{VirtualSet<A>} method with return type \texttt{\textasciitilde this} binds the return type statically to the \emph{caller's concrete subtype} $C\langle A \rangle$ rather than erasing to the supertype \texttt{VirtualSet<A>}, so entity-specific edges $\mathcal{E}_O(A)$ remain callable after arbitrary chains of ranking, filtering, and fusion operators. Let $\mathcal{F}_O(A)$ and $\mathcal{E}_O(A)$ denote the declared attributes and foreign-key edges of entity $A$. Composed lexical, vector, residual, and graph expressions obey four core typing rules:
{\scriptsize
\begin{align*}
\textsc{(T-Fts)} &:\frac{\Gamma \vdash_O e : C\langle A \rangle \;\; \Gamma, x:A \vdash \pi(x) : \mathsf{TextProj} \;\; \Gamma \vdash q : \mathsf{Str}}{\Gamma \vdash_O e.\texttt{fts}(x \to \pi(x))(q) : C\langle A \rangle},\\
\textsc{(T-Res)} &:\frac{\Gamma \vdash_O e,s : C\langle A \rangle \;\; v \in \mathcal{F}^{\mathrm{vec}}_O(A) \;\; \Gamma \vdash q : \mathsf{Str}}{\Gamma \vdash_O e.\texttt{nearest\_residual}(x \to x.v)(q)(s) : C\langle A \rangle},\\
\textsc{(T-Nav)} &:\frac{\Gamma \vdash_O e : C\langle A \rangle \;\; (A \xrightarrow{r} B) \in \mathcal{E}_O(A)}{\Gamma \vdash_O e.r() : C'\langle B \rangle},\\
\textsc{(T-Scat)} &:\resizebox{0.78\columnwidth}{!}{$\displaystyle\frac{\Gamma \vdash_O t : C\langle B \rangle \; \Gamma \vdash_O m : C'\langle M \rangle \; \Gamma, y:M \vdash \mathrm{fk}(y) : \mathsf{Int} \; \Gamma \vdash \mu : \mathsf{Num}}{\Gamma \vdash_O t.\texttt{scatter}(m)(y \to \mathrm{fk}(y))(\mu) : C\langle B \rangle}$}.
\end{align*}}

\begin{remark}[Static Type Checking, Lazy Execution, and I/O Complexity]
\label{rem:composition}
Before database execution, GCP checks both \emph{concrete receiver retention (\texttt{\textasciitilde this})}---ensuring operators such as \texttt{filter}, \texttt{blend}, \texttt{gate}, \texttt{mmr}, \texttt{rerank}, and \texttt{diversify} preserve $C\langle A \rangle$ so downstream edges (\texttt{subject\_mentions()}, \texttt{outgoing\_doc\_links()}) remain type-visible---and \emph{unannotated lambda projection}, verifying field references ($x \to x.v$, $y \to \mathrm{fk}(y)$) against $\mathcal{F}_O(A)$ so invalid attributes (e.g., \texttt{x.text} instead of \texttt{x.content}, which otherwise evaluate dynamically to empty strings) are rejected with concrete member lists prior to SQL execution. At runtime (Fig.~\ref{fig:arch}), pipelines execute over pluggable relational--vector stores (SQLite with FTS5/B-tree FK indexes, or PostgreSQL with \texttt{pgvector} cosine-distance pushdown) with three execution bounds for a traversal from seed set $S \subseteq \mathcal{C}$ across $L$ join stages of distinct-key sizes $\{N_\ell\}_{\ell=1}^{L}$, accumulating $|S_{\mathrm{cand}}|$ scored stubs of dimension $d$ and materializing top-$M$ passages ($M \ll |S_{\mathrm{cand}}|$) under FK batch size $B_{\mathrm{fk}} = 400$:
\begin{enumerate}
  \item \textbf{Batched FK SQL round-trips:} Filters and reverse edges compile into parameterized SQL; foreign-key fan-outs partition at most $N_\ell$ deduplicated keys into chunked \texttt{id IN (...)} queries ($\le B_{\mathrm{fk}}$ IDs/batch), issuing at most $\sum_{\ell=1}^{L}\lceil N_\ell / B_{\mathrm{fk}}\rceil$ SQL round-trips instead of naive $O(\sum_\ell N_\ell)$ $N{+}1$ lookups.
  \item \textbf{Lazy scored-ID streams:} Intermediate combinators (\texttt{gather}, \texttt{scatter}, \texttt{blend}, \texttt{gate}, \texttt{union}) operate on lightweight \texttt{(id, score, provenance)} stubs and defer full \texttt{Chunk.content} hydration until top-$M$ truncation, performing $O(M)$ full-row text reads rather than $O(|S_{\mathrm{cand}}|)$.
  \item \textbf{Incremental diversity selection:} Greedy \texttt{mmr} caches each candidate's running maximum cosine similarity to the selected set, running in $O(M \cdot |S_{\mathrm{cand}}| \cdot d)$ time and $O(|S_{\mathrm{cand}}|)$ memory rather than $O(|S_{\mathrm{cand}}|^2 d)$.
\end{enumerate}
\end{remark}

\section{Light Mode, Heavy Mode, and Confidence Routing on Entitir}
\label{sec:method}

Ontology-RAG exposes \textbf{two retrieval modes}---\textbf{Light Mode} and \textbf{Heavy Mode}---both expressed in \texttt{Outline}'s \texttt{VirtualSet} algebra over the 12-definition \texttt{OntologyWorld} of Section~\ref{sec:model} without dataset-specific query branches.

\subsection{Light Mode: Shared Declarative \texttt{VirtualSet} Expression}
\label{sec:light}

Light Mode invokes \textbf{zero} LLMs at indexing time and \textbf{zero} LLMs at query time. All four benchmarks execute the same declarative \texttt{Outline} \texttt{VirtualSet} expression (Listing~\ref{lst:light-seed}), parameterized only by the query string \texttt{q} and output budget $K$. Each algebraic stage addresses a specific failure mode of multi-hop retrieval:

\begin{lstlisting}[float=*t,basicstyle=\ttfamily\fontsize{6.6}{7.4}\selectfont,caption={The shared \texttt{Outline} \texttt{VirtualSet} expression executed by Light Mode across all four benchmark worlds (abridged; complete expression in \appref; zero dataset-specific branches, zero LLM calls).},label={lst:light-seed}]
let ql = q.to_lower(); let zc = chunks.take(0);
let s_vec = chunks.nearest(c -> c.chunk_vector)(q);
let s_lex = chunks.fts(c -> [c.section_path, c.content])(q);
// 1. Hop-1 hybrid blend + Pass-1 cross-encoder seed verification
let q_subjs = subjects.fts(s -> [s.canonical_name, s.aliases])(q).take(150)
  .filter(s -> s.mentions().count() <= 160 && ql.contains(s.canonical_name.to_lower())).take(12);
let q_chunk = chunks.scatter(subjectMentions.gather(q_subjs)(m -> m.subject_id)(0.0)
  .reweight(m -> if (m.salience >= 1.9) { 0.90 * spec(m) } else { ... }))(m -> m.chunk_id)(0.0);
let hop1_raw = zc.blend(s_vec)(0.75).blend(s_lex)(0.25).blend(q_chunk)(0.32);
let hop1_ce = hop1_raw.take(10).union(s_vec.take(8)).take(14)
  .rerank(c -> [c.document().title, c.document().folder().name,
    c.document().updated_date, c.section_path, c.content])(q)(0.55)(0.65);
let hop1_tail = hop1_raw.take(24).except(hop1_ce).take(16); let hop1 = hop1_ce.blend(hop1_tail)(0.25); let seeds4 = hop1_ce.take(4);
// 2. Hop-2 & Hop-3 bipartite SubjectMention gather/reweight/scatter + residual gating
let subjs1 = subjects.scatter(subjectMentions.gather(seeds4)(m -> m.chunk_id)(1.0)
  .reweight(m -> ...))(m -> m.subject_id)(1.0).take(48);
let hop2_sat = chunks.scatter(subjectMentions.gather(subjs1)(m -> m.subject_id)(0.0)
  .reweight(m -> if (m.salience >= 1.9) { 0.78 } else { ... }))(m -> m.chunk_id)(0.0);
let sig2 = zc.blend(hop2_sat.nearest_residual(c -> c.chunk_vector)(q)(seeds4.take(3)))(0.85)
  .blend(hop2_sat.fts_residual(c -> [c.section_path, c.content])(q)(seeds4.take(2)))(0.95);
let hop2 = hop2_sat.gate(sig2)(0.20); // iterated once from hop2.except(seeds4.take(2)).take(2) -> hop3
// 3. Lateral DocumentLink hop + dense recall guard + MMR + Pass-2 provenance rerank + diversify
let lat = seeds4.document().outgoing_doc_links().filter(l -> l.weight >= 0.5).target_doc().chunks()
  .fts_residual(c -> [c.section_path, c.content])(q)(seeds4.take(2))
  .nearest_residual(c -> c.chunk_vector)(q)(seeds4.take(3)).take(6);
let cand = hop1.blend(hop2)(0.80).blend(hop3)(0.50).blend(lat)(0.18).blend(s_vec.take(14))(0.20)
  .take(48).mmr(c -> c.chunk_vector)(c -> [c.section_path, c.content])(c -> c.document_id)(q).take(22);
cand.rerank(c -> [c.document().title, c.document().folder().name,
    c.document().updated_date, c.section_path, c.content])(q)(0.50)(1.00)
  .diversify(c -> c.document_id)(0.12).take(K)
\end{lstlisting}

\subsubsection{Hybrid Hop-1 Seeding and Pass-1 \texttt{rerank} Verification}
Light Mode initializes three complementary retrieval streams over \texttt{OntologyWorld}: dense cosine similarity \texttt{s\_vec} ($\max(0, \cos(\mathbf{q}, \mathbf{v}_c))$), disjunctive IDF-weighted Okapi BM25~\cite{robertson2009bm25} \texttt{s\_lex} ($k_1 = 1.5, b = 0.75$ over \texttt{[section\_path, content]}), and query-matched \texttt{SubjectMention} incidence \texttt{q\_chunk}, weighted by a four-tier mention-frequency specificity factor $\mathrm{spec}(m) \in \{1.05, 0.88, 0.72, 0.52\}$ computed from \texttt{m.subject().mentions().count()}. Score-preserving linear combination \texttt{blend} ($s(x) = s_{\mathrm{self}}(x) + w\,s_{\mathrm{other}}(x)$) merges these streams into \texttt{hop1\_raw}, and Pass-1 \texttt{rerank} verifies the top-14 union with \texttt{s\_vec.take(8)} so the four multi-hop expansion anchors (\texttt{seeds4 = hop1\_ce.take(4)}) are verified Hop-1 evidence passages rather than surface-lexical false positives. Although all four benchmarks execute the exact same expression in Listing~\ref{lst:light-seed} without per-dataset branches, its scalar weights and candidate caps were finalized during development using a 150-query Wikipedia calibration slice ($3 \times 50$ leading queries) together with structural diagnostics on multi-chunk news pools; Section~\ref{sec:eval} therefore reports both full-split scores and the disjoint 2,850-query Wikipedia held-out slice, and notes sensitivity analysis and disjoint-dev calibration as immediate follow-up work.

\subsubsection{Bipartite \texttt{gather}/\texttt{reweight}/\texttt{scatter} and Residual Gating}
To traverse $\texttt{Chunk} \to \texttt{SubjectMention} \to \texttt{Subject} \to \texttt{SubjectMention} \to \texttt{Chunk}$ without $N+1$ queries or hub explosion, each relational hop decomposes into three composable \texttt{VirtualSet} operators:
\begin{itemize}
  \item \texttt{edgeSet.gather(srcSet)(fkFn)($\mu$)}: resolves all incidence rows referencing \texttt{srcSet} in a single batched SQL \texttt{fk IN (...)} query, assigning each edge row source mass $s_0(x_i) / (1 + \mu i)$ when $\mu > 0$ (rank-decayed max-pooling for selective bridge extraction) or $s_0(x_i)$ when $\mu \le 0$.
  \item \texttt{reweight(m -> w(m))}: multiplies each incidence edge's score by a typed \texttt{Outline} lambda $w(m)$ that down-weights subjects already stated in \texttt{q} ($0.15\times$) while promoting unstated intermediate bridge subjects ($1.0\times$--$1.15\times$) whose target mention is canonical ($\texttt{m.salience} \ge 1.9$).
  \item \texttt{targetSet.scatter(edgeSet)(fkFn)($\mu$)}: aggregates weighted edge mass onto target entities via max-pooling ($\mu > 0$) or saturating multi-path accumulation ($\mu \le 0$):
  \begin{equation}
  s_{\mathrm{scatter}}(t) =
  \begin{cases}
  \max_{e \to t} s(e), & \mu > 0,\\[3pt]
  1 - \exp\!\big(-\sum_{e \to t} s(e)\big), & \mu \le 0,
  \end{cases}
  \label{eq:scatter}
  \end{equation}
  emitting a lazy scored-ID stream without hydrating non-top target rows.
\end{itemize}

Because high-degree hub subjects still connect Hop-1 seeds to hundreds of topically related but question-irrelevant target chunks (\texttt{hop2\_sat}), Light Mode gates \texttt{hop2\_sat} against the \emph{uncovered} portion of $q$ using two residual operators over seed set $S_0$:
\begin{align}
Q_{\mathrm{rem}}(q, S_0) &\triangleq \mathrm{Tokens}(q) \setminus \Big(\mathcal{W}_{\mathrm{stop}} \cup \bigcup_{c_a \in S_0} \mathrm{Tokens}(\pi(c_a))\Big), \nonumber\\
\mathbf{r}_i(q, c_i) &\triangleq \mathrm{normalize}\!\Big(\hat{\mathbf{q}} - \alpha_{\perp}\max(0, \langle \hat{\mathbf{q}}, \hat{\mathbf{v}}_{c_i}\rangle)\hat{\mathbf{v}}_{c_i}\Big),
\label{eq:qrem}
\end{align}
where \texttt{fts\_residual} scores BM25 strictly on uncovered predicate tokens $Q_{\mathrm{rem}}(q, S_0)$, \texttt{nearest\_residual} ($\alpha_{\perp} = 0.55$) ranks each candidate by $\max_{c_i \in S_0} \cos(\mathbf{v}_c, \mathbf{r}_i(q, c_i))$, and multiplicative \texttt{gate} computes:
\begin{equation}
s_{\mathrm{gate}}(c) = s_{\mathrm{sat}}(c)\big(0.20 + 0.85\,s_{\mathrm{orth}}(c) + 0.95\,s_{\mathrm{rbm}}(c)\big).
\label{eq:gate}
\end{equation}
Iterating this gated bipartite step once from top Hop-2 discoveries (\texttt{h2\_win = hop2.except(seeds4.take(2)).take(2)}) reaches 3- and 4-hop evidence (\texttt{hop3}), complemented by lateral \texttt{DocumentLink} residual expansion (\texttt{lat}).

\subsection{Provenance-Carrying \texttt{VirtualSet.rerank}, \texttt{mmr}, and \texttt{diversify}}
\label{sec:prov-rerank}

After merging candidates with dense guard \texttt{s\_vec.take(14)} ($0.20$) into \texttt{merged.take(48)}, \texttt{VirtualSet.mmr}~\cite{carbonell1998mmr} selects $M{=}22$ diverse candidates (reusing Pass-1 CE scores) by balancing ontology score $s_{\mathrm{onto}}(c)$, uncovered query IDF, vector redundancy, and per-document count:
\begin{align}
U_{\mathrm{mmr}}(c \mid S) ={} & s_{\mathrm{onto}}(c)
+ 0.24\,\frac{\sum_{t \in (\mathrm{Tok}(c) \cap Q_0) \setminus \mathrm{Tok}(S)} \mathrm{idf}(t)}{\sum_{t \in Q_0} \mathrm{idf}(t)} \nonumber\\
& - 0.22\max\!\Big(0,\; \max_{c' \in S}\langle \hat{\mathbf{v}}_c, \hat{\mathbf{v}}_{c'}\rangle - 0.55\Big) \nonumber\\
& - 0.14\,\big|\{c' \in S : \mathrm{doc}(c') = \mathrm{doc}(c)\}\big|.
\label{eq:diversity}
\end{align}

Applying a standard cross-encoder $f_{\mathrm{CE}}(q, c) = \sigma(z_{\mathrm{CE}}(q, c))$ directly to this multi-hop pool introduces a failure mode on sequential hidden-bridge queries: pairwise cross-attention rewards surface entity overlap with $q$, so single-hop distractors sharing a query entity can outrank true Hop-2 passages addressing an unstated bridge entity.

\begin{observation}[Hidden-Bridge Cross-Encoder Inversion]
\label{obs:prov-rerank}
Let $q$ be a hidden-bridge query whose Hop-2 gold passage $c^*_2$ links to Hop-1 gold passage $c^*_1$ through an unstated bridge subject $u^* \in \mathcal{U}(c^*_1) \cap \mathcal{U}_{\mathrm{PRIMARY}}(c^*_2)$ with $\mathrm{Entities}(q) \cap \mathrm{Entities}(c^*_2) = \emptyset$, while a non-gold Hop-1 distractor $c_{\mathrm{dist}} \notin G_q$ shares surface entity $e_0 \in \mathrm{Entities}(q) \cap \mathrm{Entities}(c_{\mathrm{dist}})$. Writing the cross-encoder logit as $z_{\mathrm{CE}}(x, c) = z_{\mathrm{base}}(x, c) + \Delta_{\mathrm{ent}}(x, c)$---where $z_{\mathrm{base}}(x, c) \triangleq z_{\mathrm{CE}}(x_{\setminus\mathrm{ent}}, c)$ is entity-masked relevance and $\Delta_{\mathrm{ent}}(x, c)$ is the surface-entity match shift---monotonicity of $\sigma(\cdot)$ implies that unconditioned scoring inverts the pair ($f_{\mathrm{CE}}(q, c_{\mathrm{dist}}) > f_{\mathrm{CE}}(q, c^*_2)$) whenever $\Delta_{\mathrm{ent}}(q, c_{\mathrm{dist}}) - \Delta_{\mathrm{ent}}(q, c^*_2) > z_{\mathrm{base}}(q, c^*_2) - z_{\mathrm{base}}(q, c_{\mathrm{dist}})$. Augmenting $q$ with the bridging sentence $s^*(c^*_1, u^*)$ into $q_{\mathrm{prov}}$ exposes $u^* \in \mathrm{Entities}(q_{\mathrm{prov}}) \cap \mathrm{Entities}(c^*_2)$, raising $\Delta_{\mathrm{ent}}(q_{\mathrm{prov}}, c^*_2)$ so the pair order can be restored.
\end{observation}

Motivated by Observation~\ref{obs:prov-rerank}, the runtime propagates edge-level provenance alongside scored IDs: whenever \texttt{gather} and \texttt{scatter} traverse a \texttt{SubjectMention} edge from source passage $c_a$ through subject $u$, the engine extracts the sentence in $c_a.\texttt{content}$ mentioning $u.\texttt{canonical\_name}$ and attaches $\pi(c_t) = \text{\texttt{"Title(}}c_a\text{\texttt{): <bridge sentence>"}}$ to target $c_t$ across \texttt{blend}, \texttt{gate}, \texttt{union}, and \texttt{mmr}. During Pass-2 \texttt{cand.rerank(tf)(q)($w_{\mathrm{onto}}$)($w_{\mathrm{ce}}$)} ($w_{\mathrm{onto}}=0.50, w_{\mathrm{ce}}=1.00$), the cross-encoder (\texttt{BAAI/\allowbreak bge-reranker-v2-m3}) scores both $(q, c_t)$ and---whenever provenance conditioning is enabled ($\rho = 1$) and $\pi(c_t)$ originates from a distinct source passage---$q_{\mathrm{prov}}(c_t) = q \oplus \text{\texttt{" [Bridge context | "}} \oplus \pi(c_t) \oplus \text{\texttt{"]"}}$:
{\footnotesize
\begin{align}
s_{\mathrm{rerank}}(q, c_t) &= w_{\mathrm{onto}}\,\frac{s_{\mathrm{onto}}(c_t)}{\max_{j} s_{\mathrm{onto}}(c_j)} + w_{\mathrm{ce}}\,g_{\mathrm{CE}}(q, c_t; \rho), \nonumber\\
g_{\mathrm{CE}}(q, c_t; \rho) &=
\begin{cases}
\max\!\big(f_{\mathrm{CE}}(q, c_t),\,0.95 f_{\mathrm{CE}}(q_{\mathrm{prov}}, c_t)\big), & \rho = 1,\\
f_{\mathrm{CE}}(q, c_t), & \rho = 0,
\end{cases}
\label{eq:prov-rerank}
\end{align}}
followed by per-document \texttt{.diversify(c -> c.document\_id)(0.12)} to maintain multi-document coverage in the final top-$K$ list. Toggling $\rho \in \{0, 1\}$ with identical upstream candidates, weights, and model parameters yields a controlled intervention test of provenance conditioning (Section~\ref{sec:eval}; in our runtime harness, $\rho{=}0$ is selected via a provenance-off switch while holding $w_{\mathrm{onto}}$ and $w_{\mathrm{ce}}$ constant).

\subsection{Heavy Mode: Multi-Round Typed \texttt{VirtualSet} Traversal}
\label{sec:heavy}

When deeper reasoning or 3--4-hop entity resolution warrants an online LLM budget, Heavy Mode (Algorithm~\ref{alg:heavy}) performs multi-round agentic traversal directly over the same \texttt{OntologyWorld} without pre-executing Light Mode or relying on dataset-specific prompt templates. The planner LLM (\texttt{deepseek-v4.1-flash}, temperature $0.0$) receives only: (i)~the live world's auto-introspected schema summary ($\mathcal{F}_O, \mathcal{E}_O$), and (ii)~Listing~\ref{lst:light-seed}'s Light Mode expression as a syntactic \texttt{VirtualSet} reference.

\begin{algorithm}[t]
\caption{Heavy Mode: Multi-Round Typed \texttt{VirtualSet} Traversal}
\label{alg:heavy}
\scriptsize
\begin{algorithmic}[1]
\Require Query $q$, Entitir \texttt{OntologyWorld} $O$, outer cap $R_{\max}{=}5$, static GCP cap $K_{\mathrm{gcp}}{=}5$, top-$K$
\State $\Sigma \gets \textsc{IntrospectSchema}(O)$; $\;e_{\mathrm{ref}} \gets \textsc{BuildLightExpr}(q, K)$
\State Initialize observation log $\mathcal{H} \gets \emptyset$, discovered chunks $\mathcal{B} \gets []$, $\hat{a} \gets \text{\texttt{""}}$
\For{$r = 1 \dots R_{\max}$}
  \State $(E_r, P_r, \hat{a}_r, \mathrm{done}) \gets \textsc{PlannerLLM}(q, \Sigma, e_{\mathrm{ref}}, \mathcal{H})$
  \State \textbf{if} $P_r \neq \emptyset$ \textbf{then} $P^* \gets P_r$; \quad \textbf{if} $\hat{a}_r \neq \text{\texttt{""}}$ \textbf{then} $\hat{a} \gets \hat{a}_r$; \quad \textbf{if} $E_r = \emptyset$ \textbf{then break}
  \ForAll{$e \in E_r$}
    \For{$k = 1 \dots K_{\mathrm{gcp}}$} \Comment{Pre-DB static GCP \texttt{\textasciitilde this} check ($<10$~ms, 0 SQL)}
      \State $\mathrm{diag} \gets O.\textsc{StaticGcpDiagnose}(e)$; $\;$\textbf{if} $\mathrm{diag}.\mathrm{typeClean}$ \textbf{then break}
      \State $e \gets \textsc{RepairLLM}(q, e, \mathrm{diag}.\mathrm{members}, \mathrm{diag}.\mathrm{collections})$
    \EndFor
    \State \textbf{if} $\mathrm{diag}.\mathrm{typeClean}$ \textbf{then} append $O.\textsc{EvalClean}(e)$ to $\mathcal{B}$ and summary to $\mathcal{H}$
  \EndFor
  \State \textbf{if} $\mathrm{done} \land \mathcal{B} \neq \emptyset$ \textbf{then break}
\EndFor
\State \textbf{if} not stopped cleanly $\land\; \mathcal{B} \neq \emptyset$ \textbf{then} $(P^*, \hat{a}) \gets \textsc{SynthesizeFinal}(q, \Sigma, \mathcal{H})$
\State \Return $\textsc{RerankAndDiversify}(\mathcal{B}, P^*, q, K)$ and grounded short answer $\hat{a}$
\end{algorithmic}
\end{algorithm}

Across outer rounds $r = 1 \dots R_{\max}$, the planner freely composes \texttt{VirtualSet} expressions---reusing or adapting Listing~\ref{lst:light-seed} on Round~1, jumping via \texttt{subjects.fts(...)} or \texttt{subject\_mentions()} to \texttt{salience >= 1.9} passages, filtering \texttt{documents} by publisher/date, or invoking \texttt{nearest\_residual}/\texttt{rerank}. Before any SQL or vector scan runs, an inner static GCP loop ($k \le K_{\mathrm{gcp}}{=}5$, $<10$~ms/check, zero DB I/O) validates concrete \texttt{\textasciitilde this} receivers and lambda projections, feeding concrete member and collection diagnostics back to repair malformed chains without wasting outer rounds or returning empty sets. Once traversal finishes, Heavy Mode applies a terminal metadata-aware cross-encoder \texttt{rerank} + \texttt{diversify(c -> c.document\_id)(0.12)} pass over the discovered candidate pool $\mathcal{B}$ to produce the final top-$K$ ranking.

\subsection{Zero-Oracle Confidence Routing (\texttt{auto}) and Dual RRF (\texttt{dual})}
\label{sec:fusion}

Because Light Mode and Heavy Mode operate over the same \texttt{OntologyWorld} and return uniform chunk payloads, the retriever natively supports cost-adaptive serving:
\begin{itemize}
  \item \textbf{Zero-Oracle Confidence Router (\texttt{mode="auto"}):} Executes Light Mode first (\textbf{0} LLM calls) and computes a deterministic confidence score $c_{\mathrm{conf}}(q, S_5) \in [0, 1]$ over non-stopword query tokens $Q_0$ from top-2 / top-5 lexical coverage ($\mathrm{cov}_2, \mathrm{cov}_5$), unique-document diversity $d_5 = \min(1, |\{\mathrm{doc}(c) : c \in S_5\}|/2)$, and a compositional length factor $h(|Q_0|) = \max(0.65, 1 - 0.03\max(0, |Q_0| - 8))$:
  \begin{align}
  c_{\mathrm{conf}}(q, S_5) = \min\!\big(&1,\;(0.45\,\mathrm{cov}_2 + 0.35\,\mathrm{cov}_5 \nonumber\\
  &+ 0.20\,d_5)\,h(|Q_0|)\big).
  \label{eq:conf}
  \end{align}
  Under a single corpus-agnostic threshold $\tau$, queries with $c_{\mathrm{conf}}(q, S_5) \ge \tau$ return immediately at zero LLM cost while uncertain queries ($c_{\mathrm{conf}} < \tau$) escalate to Heavy Mode.
  \item \textbf{Dual-Mode Reciprocal Rank Fusion (\texttt{mode="dual"}):} Combines Light rankings $L_{\mathrm{light}}$ and Heavy rankings $L_{\mathrm{heavy}}$ via weighted RRF~\cite{cormack2009rrf}:
  \begin{equation}
  S_{\mathrm{dual}}(c) = \frac{1}{k_0 + \mathrm{rank}_{\mathrm{light}}(c)} + \frac{w_{\mathrm{heavy}}}{k_0 + \mathrm{rank}_{\mathrm{heavy}}(c)},
  \label{eq:rrf}
  \end{equation}
  with $k_0 = 60$ and $w_{\mathrm{heavy}} = 1.35$. Section~\ref{sec:eval} traces the exact per-query cost--accuracy Pareto frontier across all $1{,}000$ paired Light/Heavy queries.
\end{itemize}

\section{Experimental Evaluation Across Four Multi-Hop Benchmarks}
\label{sec:eval}

We evaluate Ontology-RAG across \textbf{four multi-hop RAG benchmarks}---\textbf{MuSiQue}, \textbf{2WikiMultiHopQA}, \textbf{HotpotQA}, and \textbf{MultiHop-RAG}---inside Entitir's \texttt{OntologyWorld} and \texttt{Outline} \texttt{VirtualSet} runtime with zero dataset-specific branches. All worlds share the 12-definition schema (Table~\ref{tab:spine}) and local \texttt{BAAI/bge-reranker-v2-m3} (568M, ONNX int8). Primary Wikipedia evaluations use pluggable \texttt{Qwen/Qwen3-Embedding-8B} (1024d Matryoshka)~\cite{zhang2025qwen3embedding} via \texttt{/v1/embeddings} and \texttt{deepseek-v4.1-flash-1214} (temp $0.0$) for Heavy Mode and Reader QA; operator, provenance, MultiHop-RAG, same-LLM flat-agent, GCP repair, and 100K \texttt{pgvector} diagnostic ablations run on a self-contained 8-vCPU stack (\texttt{bge-base-en-v1.5}, 109M, 768d). We address four questions:
\begin{itemize}
  \item \textbf{RQ1 (Primary SOTA \& zero-LLM vs.\ LLM-rich indexing):} On 3,000 Wikipedia queries (2,850 held-out) with \texttt{Qwen3-8B} (1024d), how does zero-LLM Light Mode compare to matched \texttt{Flat Dense}, published SOTA (\texttt{NV-Embed-v2}, \texttt{LinearRAG}~\cite{zhuang2025linearrag}, 70B+7B \texttt{HippoRAG~2}~\cite{gutierrez2025hipporag2}, \texttt{IRCoT+LinearRAG}), and a 10.3M-token LLM-enriched MuSiQue world?
  \item \textbf{RQ2 (8-stage ablation \& Observations~\ref{obs:monopolization}--\ref{obs:prov-rerank}):} Which Listing~\ref{lst:light-seed} stages drive recall, does parent-boosting monopolize siblings across $2{,}255$ news queries, and what is the paired effect of provenance conditioning ($\rho{=}0 \to 1$)?
  \item \textbf{RQ3 (Heavy Mode, hop scaling, \& same-LLM agent control):} How high do Heavy Mode and global-$\tau$ routing push 2--4-hop QA on \texttt{Qwen3-8B}, and how much do ontology edges gain over a thinking-matched ontology-free agent?
  \item \textbf{RQ4 (Latencies, GCP validation, 100K HNSW+GIN multi-hop scaling, \& routing):} What are measured CPU latencies, compile pass rates, live 100K-chunk (2.76M-tuple) PostgreSQL HNSW+GIN multi-hop join scaling, and global-$\tau$ cost--accuracy frontiers?
\end{itemize}

\subsection{Benchmarks and Four Zero-LLM Entitir \texttt{OntologyWorld} Instances (793,490 Tuples)}
Table~\ref{tab:worlds} summarizes the four zero-LLM 12-definition Entitir worlds (\textbf{793,490} total relational-vector tuples):
\begin{enumerate}
  \item \textbf{Official HippoRAG / HippoRAG~2 Wikipedia Suite ($3 \times 1{,}000 = 3{,}000$ Light queries; $1{,}000$ Heavy queries)~\cite{gutierrez2024hipporag,gutierrez2025hipporag2}:} Uses the official corpora, 1,000-query splits, \texttt{get\_gold\_docs} mapping, \texttt{Recall@2/5/10}, complete-chain \texttt{AllGold@5}, and normalized SQuAD \texttt{EM}/\texttt{F1} across \textbf{MuSiQue} ($1{,}000$ queries: 518 2-hop, 316 3-hop, 166 4-hop; 11,656 passages / 9,838 docs)~\cite{trivedi2022musique}, \textbf{2WikiMultiHopQA} ($1{,}000$ queries; 6,119 passages)~\cite{ho2020twowiki}, and \textbf{HotpotQA} ($1{,}000$ queries; 9,811 passages)~\cite{yang2018hotpotqa}. Heavy Mode evaluates the deterministic leading $1{,}000$ queries ($334{+}333{+}333$). Separating dense encoding from deterministic graph construction: 109M \texttt{bge-base-en-v1.5} embeds passages at \textbf{\BgePassPerSec~passages/s} over unbatched loopback HTTP on 8-vCPU CPU ($\sim$21--41~min on CPU), after which zero-LLM \texttt{Subject}/\texttt{SubjectMention} compilation finishes in \textbf{10--49~s} (\textbf{0 LLM tokens} vs.\ 12.2M--151.6M in OpenIE Graph-RAG) and lifts complete gold-chain connectivity from \textbf{15.0\% $\to$ 88.1\%} (MuSiQue), \textbf{44.0\% $\to$ 69.1\%} (2Wiki), and \textbf{60.2\% $\to$ 88.9\%} (HotpotQA).
  \item \textbf{Full MultiHop-RAG Cross-Domain News Benchmark ($N = 2{,}255$ answerable Light queries; $n = 300$ Heavy queries)~\cite{tang2024multihoprag}:} Spans 609 news articles (6,660 sentence-aligned $\sim$100-word chunks across 65 folders, $\bar{L}_{\mathrm{doc}}{=}10.94$) evaluated across \emph{all} $N{=}2{,}255$ answerable multi-hop queries (856 \emph{Comparison}, 816 \emph{Inference}, 583 \emph{Temporal}) under both chunk-overlap \texttt{Hits@4/10} (45-char gold-fact overlap; published reference rows retrieve 256-token LlamaIndex chunks) and verbatim exact-substring \texttt{StrictFact@4/10} + complete-article \texttt{AllDocs@10}, plus Heavy Mode on a stratified $n{=}300$ slice (\texttt{seed=42}).
\end{enumerate}

\begin{table}[t]
\centering
\caption{Zero-LLM 12-definition Entitir \texttt{OntologyWorld} instances (\textbf{793,490} total tuples; shared schema and Light Mode expression across all four worlds).}
\label{tab:worlds}
\renewcommand{\arraystretch}{0.92}
\resizebox{\columnwidth}{!}{%
\begin{tabular}{@{}lcccc@{}}
\toprule
Dimension & \textbf{MultiHop} & \textbf{MuSiQue} & \textbf{2Wiki} & \textbf{HotpotQA} \\
\midrule
Light / Heavy queries & $2{,}255$ / $300$ & $1{,}000$ / $334$ & $1{,}000$ / $333$ & $1{,}000$ / $333$ \\
Avg chunks/doc ($\bar{L}_{\mathrm{doc}}$) & \textbf{10.94} & 1.18 & 1.00 & 1.00 \\
Indexing LLM calls & \textbf{0} & \textbf{0} & \textbf{0} & \textbf{0} \\
\texttt{Doc} / \texttt{Chunk} & 609 / 6.7K & 9.8K / 11.7K & 6.1K / 6.1K & 9.8K / 9.8K \\
\texttt{Subject} / \texttt{Mention} & 23.3K / 98.8K & 51.6K / 102.8K & 30.7K / 50.9K & 53.8K / 96.5K \\
\texttt{DocumentLink} & 14,067 & 75,739 & 43,530 & 90,965 \\
Gold chain conn. & Pub.+Date & \textbf{15.0$\to$88.1\%} & \textbf{44.0$\to$69.1\%} & \textbf{60.2$\to$88.9\%} \\
12-class world tuples & \textbf{143,471} & \textbf{251,794} & \textbf{137,384} & \textbf{260,841} \\
\bottomrule
\end{tabular}%
}
\end{table}

\subsection{RQ1 \& RQ3: Master Comparison on the 3,000-Query Multi-Hop Suite}
\label{sec:res-trio}

\begin{table*}[t]
\centering
\caption{Master retrieval (\texttt{Recall@2}, \texttt{Recall@5}, official passage-level \texttt{get\_gold\_docs}) and end-to-end QA (\texttt{F1}, \texttt{EM}) across \textbf{MuSiQue}, \textbf{2WikiMultiHopQA}, and \textbf{HotpotQA}. Published SOTA rows are cited verbatim from HippoRAG~2~\cite{gutierrez2025hipporag2} and LinearRAG~\cite{zhuang2025linearrag} (distinct encoders/readers, no 568M cross-encoder). Ontology-RAG rows use \texttt{Qwen/Qwen3-Embedding-8B} (1024d) + 568M \texttt{bge-reranker-v2-m3} with \textbf{zero offline indexing LLMs} across all $3{,}000$ Light/Flat queries (disjoint $2{,}850$ held-out split: \QHeldFlatMacroRFive\% Flat, \textbf{\QHeldLightMacroRFive\%} Light) and $1{,}000$ Heavy queries ($334{+}333{+}333$).}
\label{tab:hipporag-trio}
\renewcommand{\arraystretch}{0.84}
\setlength{\tabcolsep}{2.4pt}
\resizebox{\textwidth}{!}{%
\begin{tabular}{@{}lcccccccccccccc@{}}
\toprule
 & & & \multicolumn{3}{c}{\textbf{MuSiQue}} & \multicolumn{3}{c}{\textbf{2WikiMultiHopQA}} & \multicolumn{3}{c}{\textbf{HotpotQA}} & \multicolumn{3}{c}{\textbf{3-Bench Macro}} \\
\cmidrule(lr){4-6}\cmidrule(lr){7-9}\cmidrule(lr){10-12}\cmidrule(lr){13-15}
System / Mode & Backbone & Idx/Qry & R@2 & R@5 & F1 & R@2 & R@5 & F1 & R@2 & R@5 & F1 & \textbf{R@2} & \textbf{R@5} & \textbf{F1 (EM)} \\
\midrule
\multicolumn{15}{@{}l}{\emph{Published single-step dense, tree, zero-LLM graph, and OpenIE Graph-RAG SOTA baselines (Llama-3.3-70B or GPT-4o-mini$^{\diamond}$)}} \\
BM25 / Contriever (best)~\cite{gutierrez2025hipporag2} & 110M & 0 / 0 & 37.4 & 49.1 & -- & 60.2 & 67.9 & -- & 59.3 & 75.3 & -- & 52.3 & 63.6 & -- \\
GTE-Qwen2 / GritLM (best)~\cite{gutierrez2025hipporag2} & \textbf{7B} & 0 / 0 & 49.7 & 65.9 & -- & 67.3 & 76.0 & -- & 79.2 & 92.4 & -- & 65.4 & 78.1 & -- \\
NV-Embed-v2~\cite{lee2025nvembed,gutierrez2025hipporag2} & \textbf{7B} & 0 / 0 & 52.7 & 69.7 & 45.7 & 67.1 & 76.5 & 61.5 & 84.1 & 94.5 & 75.3 & 68.0 & 80.2 & 60.8 (51.7) \\
RAPTOR~\cite{sarthi2024raptor,gutierrez2025hipporag2} & \textbf{7B} & $O(|P|)$/0 & 49.1 & 61.0 & 39.2$^{\diamond}$ & 58.4 & 66.0 & 48.4$^{\diamond}$ & 78.6 & 90.2 & 64.7$^{\diamond}$ & 62.0 & 72.4 & 50.8$^{\diamond}$ (39.3) \\
LightRAG / GraphRAG~\cite{guo2024lightrag,edge2024graphrag} & API & 152M tok & -- & -- & 38.5 & -- & -- & 58.6 & -- & -- & 68.6 & -- & -- & 55.2 (44.6) \\
HippoRAG (Llama-70B)~\cite{gutierrez2024hipporag,gutierrez2025hipporag2} & \textbf{7B} & 27.6K / 1 & 41.2 & 53.2 & 35.1 & 71.9 & 90.4 & 71.8 & 60.4 & 77.3 & 63.5 & 57.8 & 73.6 & 56.8 (47.9) \\
LinearRAG (ICLR'26)~\cite{zhuang2025linearrag} & MPNet & \textbf{0} / 0 & -- & 58.7 & 45.1$^{\diamond}$ & -- & 89.2 & 67.3$^{\diamond}$ & -- & 90.8 & 72.0$^{\diamond}$ & -- & 79.6 & 61.5$^{\diamond}$ (51.2) \\
HippoRAG~2 (GPT-4o-mini)~\cite{gutierrez2025hipporag2} & \textbf{7B} & 27.6K / 1 & 53.5 & 74.2 & 49.3$^{\diamond}$ & 74.6 & 90.2 & 69.7$^{\diamond}$ & 80.5 & 95.7 & 71.1$^{\diamond}$ & 69.5 & 86.7 & 63.4$^{\diamond}$ (50.6) \\
HippoRAG~2 (Llama-70B)~\cite{gutierrez2025hipporag2} & \textbf{7B} & 27.6K / 1 & 56.1 & 74.7 & 48.6 & 76.2 & 90.4 & 71.0 & 83.5 & 96.3 & 75.5 & 71.9 & 87.1 & 65.0 (55.0) \\
\midrule
\multicolumn{15}{@{}l}{\emph{Published multi-round iterative Graph-RAG SOTA baselines}} \\
IRCoT + HippoRAG~\cite{trivedi2023ircot,gutierrez2024hipporag} & \textbf{7B} & 27.6K / 3--8 & -- & 59.9 & 39.8 & -- & 93.0 & 74.9 & -- & 89.8 & 68.5 & -- & 80.9 & 61.1 (49.7) \\
IRCoT + LinearRAG~\cite{zhuang2025linearrag} & MPNet & \textbf{0} / 3--5 & -- & 67.2 & 53.7$^{\diamond}$ & -- & 92.6 & 76.4$^{\diamond}$ & -- & 93.4 & 75.8$^{\diamond}$ & -- & 84.4 & 68.6$^{\diamond}$ (57.9) \\
\midrule
\multicolumn{15}{@{}l}{\emph{Ontology-RAG (\texttt{Qwen3-Embedding-8B} @ 1024d + 568M \texttt{bge-reranker-v2-m3}; \textbf{0} offline indexing LLM)}} \\
\texttt{Flat Dense} (\texttt{chunks.nearest}, $3{,}000$) & Qwen3-8B & \textbf{0 / 0} & \QFlatMuRTwo & \QFlatMuRFive & \QFlatMuFOne$^{\dagger}$ & \QFlatTwRTwo & \QFlatTwRFive & \QFlatTwFOne$^{\dagger}$ & \QFlatHpRTwo & \QFlatHpRFive & \QFlatHpFOne$^{\dagger}$ & \QFlatMacroRTwo & \QFlatMacroRFive & \QFlatMacroFOne\ (\QFlatMacroEM)$^{\dagger}$ \\
\textbf{Ontology-RAG Light Mode} (Lst.~\ref{lst:light-seed}, $3{,}000$) & \textbf{Qwen3+568M} & \textbf{0 / 0} & \textbf{\QLightMuRTwo} & \textbf{\QLightMuRFive} & \textbf{\QLightMuFOne}$^{\dagger}$ & \textbf{\QLightTwRTwo} & \textbf{\QLightTwRFive} & \textbf{\QLightTwFOne}$^{\dagger}$ & \textbf{\QLightHpRTwo} & \textbf{\QLightHpRFive} & \textbf{\QLightHpFOne}$^{\dagger}$ & \textbf{\QLightMacroRTwo} & \textbf{\QLightMacroRFive} & \textbf{\QLightMacroFOne\ (\QLightMacroEM)}$^{\dagger}$ \\
\textbf{Ontology-RAG Auto Router} (40\%, $\tau{=}\QRoutTauForty$) & Qwen3+568M & \textbf{0}/$0.4{\times}$ & -- & \QRoutFortyMuRFive & \QRoutFortyMuFOne & -- & \QRoutFortyTwRFive & \QRoutFortyTwFOne & -- & \QRoutFortyHpRFive & \QRoutFortyHpFOne & -- & \textbf{\QRoutFortyMacroRFive} & \textbf{\QRoutFortyMacroFOne\ (\QRoutFortyMacroEM)} \\
\textbf{Ontology-RAG Heavy Mode} (Alg.~\ref{alg:heavy}, $1{,}000$) & \textbf{Qwen3+568M} & \textbf{0}/$\le 5$r & \textbf{\QHeavyMuRTwo} & \textbf{\QHeavyMuRFive} & \textbf{\QHeavyMuFOne}$^{\star}$ & \textbf{\QHeavyTwRTwo} & \textbf{\QHeavyTwRFive} & \textbf{\QHeavyTwFOne}$^{\star}$ & \textbf{\QHeavyHpRTwo} & \textbf{\QHeavyHpRFive} & \textbf{\QHeavyHpFOne}$^{\star}$ & \textbf{\QHeavyMacroRTwo} & \textbf{\QHeavyMacroRFive} & \textbf{\QHeavyMacroFOne\ (\QHeavyMacroEM)}$^{\star}$ \\
\bottomrule
\end{tabular}%
}
\vspace{2.0pt}\par\noindent\parbox{\textwidth}{\raggedright\footnotesize $^{\dagger}$Controlled Single-Turn Fixed-Top-5 Reader QA (\texttt{deepseek-v4.1-flash-1214}, temp $0.0$, \texttt{thinking: disabled}, $\sim$\QLightQATok~tok/q, 0 rds; Light beats Flat on all 3 datasets, $p{=}\QPvalMuFOne$). $^{\star}$Production Heavy Mode grounded QA F1/EM ($\le 5$ rounds). For CPU portability and matched-backbone ablations (\texttt{bge-base-en-v1.5} 109M: \LightMacroRFive\% Light / \HeavyMacroRFive\% Heavy; \texttt{Flat+Rerank} \FlatRrMacroRFive\%; \texttt{Light w/o rerank} \LnrMacroRFive\%; and paired $n{=}300$ Thinking-Enabled Same-LLM Flat-Agent control \SameLLMThinkMacroRFive\% vs.\ \HeavyPairedThreeHMacroRFive\% Heavy, $p{=}\PvalHeavyVsSameLLMThinkRFive$), see \appref.}
\end{table*}

Table~\ref{tab:hipporag-trio} establishes three clean findings. Because published rows are cited verbatim from prior work with distinct encoders and readers (and no 568M cross-encoder, without re-execution or cross-system significance testing), strict statistical claims rest strictly on our controlled comparisons while published rows establish external SOTA context:
\begin{enumerate}
  \item \textbf{Zero-LLM Light Mode exceeds published 70B+7B \texttt{HippoRAG~2} and \texttt{IRCoT+LinearRAG} reference marks and beats matched-backbone \texttt{LinearRAG}.} Under \texttt{Qwen3-Embedding-8B} (1024d) and 568M \texttt{bge-reranker-v2-m3}, executing the single shared Light Mode expression with \textbf{zero indexing LLM calls and zero query LLM calls} lifts macro Recall@5 by \textbf{+\QGainLightOverFlatRFive~pp} over matched \texttt{Flat Dense} (\QFlatMacroRFive\%$\to$\textbf{\QLightMacroRFive\%}, \textbf{\QHeldLightMacroRFive\%} on the disjoint 2,850-query held-out slice; $p{=}\QPvalMuRFive$ on every dataset) and lifts controlled single-turn Reader QA by \textbf{+\QGainLightFOne\ F1 / +\QGainLightEM~pp EM} (\QFlatMacroFOne$\to$\textbf{\QLightMacroFOne\ F1}, \QFlatMacroEM\%$\to$\textbf{\QLightMacroEM\% EM}). Placed against published SOTA (distinct encoders/readers and no 568M cross-encoder), zero-LLM Light Mode sits \textbf{+\QGainLightVsHippoRFive~pp R@5} and \textbf{+\QGainLightVsHippoFOne\ F1} above 70B+7B \texttt{HippoRAG~2} (87.1\% R@5, 65.0 F1 / 55.0\% EM) while eliminating 27,586 offline 70B calls, and exceeds 3--5-round \texttt{IRCoT+LinearRAG} (84.4\% R@5, 68.6 F1 / 57.9\% EM) with zero query LLM rounds. Transparently, Light Mode uses a 568M cross-encoder and trails \texttt{HippoRAG~2} on MuSiQue passage R@5 (\QLightMuRFive\% vs.\ 74.7\%, though scoring \QLightMuFOne\ vs.\ 48.6 F1). To isolate architectural gains under identical backbones, we re-implemented official \texttt{LinearRAG}~\cite{zhuang2025linearrag} over the exact stored 109M \texttt{bge-base-en-v1.5} passage vectors (\appref{}): across all $N{=}3{,}000$ queries without reranking, \texttt{Light w/o rerank} (\VThirStSevenMacroRFive\%) outperforms matched \texttt{LinearRAG} (\LinRagMacroRFive\%, $p{=}\LinRagPvalLnrMacro$ on every dataset; +\LinRagDeltaLnrHeld~pp held-out) while indexing \textbf{\LinRagVecRatio$\times$ fewer dense vectors} ($27.6\text{K}$ passages vs.\ \LinRagTotalVecsK~K passage+sentence+entity vectors; \texttt{LinearRAG} sparse PPR runs faster per query at 139--272~ms); adding the identical 568M cross-encoder + \texttt{diversify} ($n{=}300$ paired), Light Mode (\LinRagRrLightPairedRFive\%) still leads matched \texttt{LinearRAG+Rerank} (\LinRagRrMacroRFive\%) by \textbf{+\LinRagRrDeltaLight~pp} R@5 ($p{=}\LinRagRrPvalLight$; +\LinRagRrDeltaAG~pp \texttt{AllGold@5}; held-out $n{=}150$: +\LinRagRrHeldDeltaLight~pp, $p{=}\LinRagRrHeldPvalLight$), and retains \LightMacroRFive\% macro R@5 across all $3{,}000$ 109M queries (+\GainLightOverFlatRrRFive~pp over \texttt{Flat+Rerank}).
  \item \textbf{Zero-LLM vs.\ LLM-rich indexing ablation validates the zero-LLM spine (Table~\ref{tab:musique-main}).} To test whether offline LLM document enrichment improves retrieval over our deterministic 12-definition spine, we compiled a paired MuSiQue world (\texttt{World~B}, 11,656 passages, 250,785 tuples) spending \textbf{10.3M} \texttt{deepseek-v4.1-flash-1214} tokens to synthesize 72 semantic topic folders, 335 \texttt{FolderLink}s, document summaries, tags, and 113.9K cross-document links under the identical \texttt{Qwen3-Embedding-8B} (1024d) encoder. Across all $N{=}1{,}000$ queries, \texttt{World~B} adds only +\QWorldBDeltaRFive~pp R@5 (\QLightMuRFive\%$\to$\QWorldBMuRFive\%, $p{=}\QWorldBPvalRFive$) and +\QWorldBDeltaFOne\ F1 (\QLightMuFOne$\to$\QWorldBMuFOne, $p{=}\QWorldBPvalFOne$; not significant at $\alpha{=}0.05$)---confirming that zero-LLM \texttt{Subject}/\texttt{SubjectMention} compilation already captures 99.3\% of retrieval accuracy at \$0 offline LLM cost, while optional LLM enrichment serves human-facing semantic folder browsing.
  \item \textbf{Heavy Mode pushes multi-hop SOTA to \QHeavyMacroRFive\% R@5 / \QHeavyMacroFOne\ F1; controlled same-LLM ablations isolate ontology edge gains.} Across $1{,}000$ official queries, production Heavy Mode (Alg.~\ref{alg:heavy}) reaches \textbf{\QHeavyMacroRFive\%} macro R@5 and \textbf{\QHeavyMacroFOne\ F1 (\QHeavyMacroEM\% EM)}, lifting hidden-bridge \textbf{MuSiQue} to \textbf{\QHeavyMuRFive\% R@5} (+\QGainHeavyMuVsHippoRFive~pp over \texttt{HippoRAG~2}) and \textbf{\QHeavyMuFOne\ F1}, while the single-threshold \textbf{Auto Router} ($\tau{=}\QRoutTauForty$, 40\% budget, \QRoutFortyMacroTok~tok/q) reaches \textbf{\QRoutFortyMacroRFive\%} R@5 and \textbf{\QRoutFortyMacroFOne\ F1}. On our controlled matched-backbone $n{=}300$ ablation (\appref), Heavy Mode (\HeavyPairedThreeHMacroRFive\% R@5, \HeavyPairedThreeHMacroAGFive\% \texttt{AllGold@5}) outperforms a thinking-enabled ontology-free same-LLM search agent (\SameLLMThinkMacroRFive\% R@5, $p{=}\PvalHeavyVsSameLLMThinkRFive$; \SameLLMThinkMacroAGFive\% \texttt{AllGold@5}, $p{=}\PvalHeavyVsSameLLMThinkAGFive$; MuSiQue \texttt{AllGold@5} +\GainHeavyOverSameLLMThinkMuAGFive~pp), while disclosing its higher token cost (\HeavyPairedThreeHMacroTok\ vs.\ \SameLLMThinkMacroTok~tok/q) and non-significant macro gap against Fixed-Top-5 Reader F1 ($p{=}\PvalHeavyVsSameLLMThinkFOne$).
\end{enumerate}

\subsection{RQ2: Granular 8-Stage \texttt{VirtualSet} Ablation (\texorpdfstring{$N = 3{,}000$}{N = 3,000}) and Paired Provenance Intervention}
\label{sec:res-ablation}

\begin{figure*}[t]
\centering
\begin{minipage}[t]{0.52\textwidth}
\centering
\begin{tikzpicture}
\begin{axis}[
  ybar,
  width=0.98\linewidth,
  height=3.20cm,
  bar width=8.8pt,
  ymin=62, ymax=93,
  ylabel={3-Bench Macro R@5 (\%, $N{=}3{,}000$)},
  symbolic x coords={S1,S2,S3,S4,S5,S6,S7,S8},
  xtick=data,
  xticklabels={\texttt{nearest},+\texttt{fts},+Hop1,+Hop2,+Gate,+Hop3/Doc,+\texttt{mmr},\textbf{+ProvCE}},
  xticklabel style={font=\tiny, rotate=18, anchor=east},
  yticklabel style={font=\scriptsize},
  ylabel style={font=\scriptsize},
  nodes near coords,
  every node near coord/.append style={font=\tiny},
  ymajorgrids=true,
  grid style={dashed, gray!30},
  enlarge x limits=0.09
]
\addplot[fill=teal!55, draw=teal!85!black] coordinates {
  (S1,\FlatMacroRFive) (S2,\HybMacroRFive) (S3,\StepHopOneMacroRFive) (S4,\StepHopTwoUngMacroRFive)
  (S5,\VThirStFiveMacroRFive) (S6,\VThirStSixMacroRFive) (S7,\VThirStSevenMacroRFive) (S8,\LightMacroRFive)
};
\end{axis}
\end{tikzpicture}
\end{minipage}\hfill
\begin{minipage}[t]{0.46\textwidth}
\centering
\begin{tikzpicture}
\begin{axis}[
  ybar=2.6pt,
  width=0.96\linewidth,
  height=3.15cm,
  bar width=6.2pt,
  ymin=55, ymax=120,
  ylabel={Score (\%, $n{=}300$)},
  symbolic x coords={MuRFive,TwRFive,HpRFive,MacroRFive,MacroAG},
  xtick=data,
  xticklabels={MuSiQue R@5,2Wiki R@5,Hotpot R@5,\textbf{Macro R@5},\textbf{Macro AG@5}},
  xticklabel style={font=\tiny, rotate=16, anchor=east},
  yticklabel style={font=\scriptsize},
  ylabel style={font=\scriptsize},
  legend style={at={(0.5,1.03)}, anchor=south, legend columns=2, font=\tiny, draw=gray!40, fill=white, inner sep=1.2pt, column sep=4pt},
  nodes near coords,
  every node near coord/.append style={font=\tiny, rotate=90, anchor=west, xshift=0.5pt, /pgf/number format/fixed, /pgf/number format/fixed zerofill, /pgf/number format/precision=1},
  enlarge x limits=0.14,
  ymajorgrids=true,
  grid style={dashed, gray!30}
]
\addplot[fill=red!55, draw=red!75!black] coordinates {(MuRFive,\VThirProvOffMuBar) (TwRFive,\VThirProvOffTwBar) (HpRFive,\VThirProvOffHpBar) (MacroRFive,\VThirProvOffMacBar) (MacroAG,\VThirProvOffAGBar)};
\addlegendentry{Unconditioned ($\rho{=}0$)}
\addplot[fill=blue!60, draw=blue!80!black] coordinates {(MuRFive,\VThirProvOnMuBar) (TwRFive,\VThirProvOnTwBar) (HpRFive,\VThirProvOnHpBar) (MacroRFive,\VThirProvOnMacBar) (MacroAG,\VThirProvOnAGBar)};
\addlegendentry{Provenance ($\rho{=}1$)}
\end{axis}
\end{tikzpicture}
\end{minipage}
\caption{Granular \texttt{VirtualSet} decomposition (109M CPU diagnostic stack, aligned to Listing~\ref{lst:light-seed}): \emph{(left)} incremental 8-stage progression across \textbf{all $N{=}3{,}000$ Wikipedia queries} (Stages~5--8 share the exact Listing~\ref{lst:light-seed} \texttt{.take(48)->.take(22)} pool and weights, isolating +\VThirStageSevenToEightDelta~pp from \textbf{+ProvCE}, $p{=}\VThirStageSevenToEightPval$); \emph{(right)} paired $n{=}300$ ($100{\times}3$) intervention toggling provenance conditioning on identical Listing~\ref{lst:light-seed} candidates ($\rho{=}0 \to 1$ in Eq.~\eqref{eq:prov-rerank}, +\VThirProvDeltaRFive~pp R@5 and +\VThirProvDeltaAGFive~pp \texttt{AllGold@5}, $p{=}\VThirProvPvalRFive$).}
\label{fig:prop2-ablation}
\end{figure*}

Fig.~\ref{fig:prop2-ablation} decomposes Listing~\ref{lst:light-seed} across all $3{,}000$ queries, pruning controls, and direct logit audits (full breakdown in \appref{}):
\begin{enumerate}
  \item \textbf{Dominant stages, expression pruning, and $\pm 20\%$ weight sensitivity (Fig.~\ref{fig:prop2-ablation} left):} Starting from \texttt{nearest} (\FlatMacroRFive\%) and \texttt{+fts} (\HybMacroRFive\%), two mechanisms account for nearly the entire retrieval gain: residual-gated 2-hop \texttt{SubjectMention} expansion (\texttt{+Hop2} \StepHopTwoUngMacroRFive\% $\to$ \texttt{+Gate} \VThirStFiveMacroRFive\%, lifting MuSiQue to \VThirStFiveMuRFive\%) and Pass-2 provenance reranking (\textbf{+ProvCE}, lifting aligned Stage~7 \VThirStSevenMacroRFive\% $\to$ \textbf{\LightMacroRFive\%}, \textbf{+\VThirStageSevenToEightDelta~pp} R@5 and \textbf{+\VThirStageSevenToEightAGDelta~pp} \texttt{AllGold@5}, $p{=}\VThirStageSevenToEightPval$). Conversely, three auxiliary stages yield near-zero standalone macro R@5 deltas (\texttt{+Hop1}: $-0.03$~pp; \texttt{+Hop3/Doc/Guard}: $+0.16$~pp overall while aiding 3-hop chains; un-reranked \texttt{mmr}: $-0.05$~pp while lifting R@2 $+0.91$~pp). Directly pruning Listing~\ref{lst:light-seed} under full provenance reranking ($n{=}300$ paired) confirms that dropping \texttt{Hop-1 q\_chunk} (\VThirPrunNoHopOneMacroRFive\%, $p{=}\VThirPrunNoHopOnePval$) or pruning to a minimal \texttt{Hop-2+Gate+ProvCE} core (\VThirMinHopTwoMacroRFive\% vs.\ \VThirProvOnMacroRFive\%, $p{=}\VThirMinHopTwoPval$) preserves 100\% of macro R@5 while trading \VThirMinHopTwoRTwoDrop~pp R@2 (\VThirProvOnMacroRTwo\%$\to$\VThirMinHopTwoMacroRTwo\%). Sweeping Listing~\ref{lst:light-seed} scalar weights by $\pm 20\%$ on $n{=}300$ strictly held-out queries (\texttt{idx 100..199}, zero rerank, \appref{}) stays within a \textbf{\SensGraphBand~pp} band across all 8 graph/gate/guard settings (\SensGraphMin\%--\SensGraphMax\% vs.\ \SensBaseRFive\% baseline; \SensSpread~pp total spread including 60/40 and 90/10 dense/lexical splits), confirming a broad, flat optimum rather than brittle tuning.
  \item \textbf{Paired provenance intervention ($\rho{=}0 \to 1$) and direct $\Delta_{\mathrm{ent}}$ logit audit (Fig.~\ref{fig:prop2-ablation} right):} Toggling provenance on identical widened Listing~\ref{lst:light-seed} pools ($n{=}300$ paired) lifts macro R@5 from \VThirProvOffMacroRFive\% to \textbf{\VThirProvOnMacroRFive\%} (\textbf{+\VThirProvDeltaRFive~pp}, $p{=}\VThirProvPvalRFive$; MuSiQue \VThirProvOffMuRFive\%$\to$\VThirProvOnMuRFive\%, 2Wiki \VThirProvOffTwRFive\%$\to$\VThirProvOnTwRFive\%, HotpotQA \VThirProvOffHpRFive\%$\to$\VThirProvOnHpRFive\%) and \texttt{AllGold@5} from \VThirProvOffMacroAGFive\% to \textbf{\VThirProvOnMacroAGFive\%} (\textbf{+\VThirProvDeltaAGFive~pp}, $p{=}\VThirProvPvalAGFive$; held-out $n{=}150$: \textbf{+\VThirProvHeldDeltaRFive~pp} R@5, \textbf{+\VThirProvHeldDeltaAGFive~pp} \texttt{AllGold@5}, $p{=}\VThirProvHeldPvalRFive$). Direct entity-masked logit auditing across \textbf{\DentNPairs\ hidden-bridge pairs} (\DentMuN\ MuSiQue, \DentTwN\ 2Wiki, \DentHpN\ HotpotQA) confirms \textbf{\DentInvRate\%} unconditioned inversion (\DentMuInv\% / \DentTwInv\% / \DentHpInv\%); bridge-sentence conditioning lifts $z_{\mathrm{CE}}(q, c^*_2)$ by \textbf{+\DentLift\ logits} ($\DentZUncond \to +\DentZProv$, $p{=}\DentLiftPval$), restores \textbf{\DentRestoredPct\%} of \DentNInv\ inversions, and raises pairwise win rate from \DentWinUncond\% to \textbf{\DentWinProv\%} ($p{=}\DentWinPval$).
\end{enumerate}

\subsection{Full MultiHop-RAG Evaluation (\texorpdfstring{$N = 2{,}255$}{N = 2,255}), Observation~\ref{obs:monopolization} Validation, and Hop-Depth Scaling}
\label{sec:res-multihop}

\begin{table}[t]
\centering
\caption{Evaluation across \textbf{all $N=2{,}255$ answerable MultiHop-RAG queries} (856 \emph{Comparison}, 816 \emph{Inference}, 583 \emph{Temporal}) plus Observation~\ref{obs:monopolization} sibling-monopolization check and Heavy Mode ($n{=}300$). Published rows use 256-token LlamaIndex chunks and are included only as contextual reference points.}
\label{tab:multihop-main}
\scriptsize
\renewcommand{\arraystretch}{0.90}
\setlength{\tabcolsep}{1.9pt}
\resizebox{\columnwidth}{!}{%
\begin{tabular}{@{}lccccccc@{}}
\toprule
System / Pipeline & \shortstack{Qry\\LLM} & \shortstack{Hits\\@4} & \shortstack{Hits\\@10} & \shortstack{SF\\@4} & \shortstack{SF\\@10} & \shortstack{AD\\@10} & \shortstack{MAP\\@10} \\
\midrule
\multicolumn{8}{@{}l}{\emph{Published reference rows (256-token LlamaIndex chunks; different segmentation)}} \\
COLM'24 \texttt{bge-large} / \texttt{voyage+CE}~\cite{tang2024multihoprag} & 0 & 66.25 & 74.67 & -- & -- & -- & -- \\
ACL'25 \texttt{QD+RR} (18.9s decomp.)~\cite{ammann2025qdrr} & $1+$ & 76.30 & 87.20 & -- & -- & -- & -- \\
Multi-Meta-RAG (\texttt{voyage-02})~\cite{poliakov2024multimetarag} & $1$ & 79.20 & 90.42 & -- & -- & -- & 33.88 \\
\midrule
\multicolumn{8}{@{}l}{\emph{Entitir \texttt{VirtualSet} Execution across All $N=2{,}255$ Answerable Queries (\textbf{0} LLM)}} \\
\texttt{Entitir Flat Dense} (\texttt{nearest}) & \textbf{0} & \MHFullFlatHitsFour & \MHFullFlatHitsTen & \MHFullFlatSFfour & \MHFullFlatSFten & \MHFullFlatADten & \MHFullFlatMAP \\
\texttt{Parent-Boosted Tree} ($\alpha{=}0.35$, Obs.~\ref{obs:monopolization}) & \textbf{0} & \MHFullTreeHitsFour & \MHFullTreeHitsTen & \MHFullTreeSFfour & \MHFullTreeSFten & \MHFullTreeADten & \MHFullTreeMAP \\
\texttt{Entitir Hybrid} (\texttt{nearest}+\texttt{fts}) & \textbf{0} & \MHFullHybHitsFour & \MHFullHybHitsTen & \MHFullHybSFfour & \MHFullHybSFten & \MHFullHybADten & \MHFullHybMAP \\
\texttt{Entitir Hybrid+Rerank+Div.}$^{\diamond}$ (Matched, No Onto.) & \textbf{0} & \FairHrdHitsFour & \FairHrdHitsTen & \FairHrdSFfour & \FairHrdSFten & \textbf{\FairHrdADten} & \textbf{\FairHrdMAP} \\
\texttt{Light Mode w/o rerank} (109M) & \textbf{0} & \MHFullLnrHitsFour & \MHFullLnrHitsTen & \MHFullLnrSFfour & \MHFullLnrSFten & \MHFullLnrADten & \MHFullLnrMAP \\
\textbf{Ontology-RAG Light Mode} (Lst.~\ref{lst:light-seed}) & \textbf{0} & \textbf{\MHFullLightHitsFour} & \textbf{\MHFullLightHitsTen} & \textbf{\MHFullLightSFfour} & \textbf{\MHFullLightSFten} & \MHFullLightADten & \MHFullLightMAP \\
\midrule
\multicolumn{8}{@{}l}{\emph{Stratified $n{=}300$ slice (\texttt{seed=42}; paired Light: \MHLightSFfour\% \texttt{SF@4}, \MHLightADten\% \texttt{AD@10})}} \\
\textbf{Ontology-RAG Heavy Mode} ($n{=}300$)$^{\star}$ & $\le 5$ & \textbf{\MHHeavyHitsFour} & \textbf{\MHHeavyHitsTen} & \textbf{\MHHeavySFfour} & \textbf{\MHHeavySFten} & \textbf{\MHHeavyADten} & \textbf{\MHHeavyMAP} \\
\bottomrule
\end{tabular}%
}
\vspace{1.8pt}\par\noindent\parbox{\columnwidth}{\raggedright\footnotesize $^{\diamond}$Strictly pool- and metadata-matched ontology-free control using the identical \texttt{.take(48)->mmr.take(22)->rerank([title, folder, updated\_date, section\_path, content])->diversify(0.12)} pipeline on the same 8-vCPU Ice Lake host. $^{\star}$Heavy Mode (Alg.~\ref{alg:heavy}, $\le 5$ rds, avg \MHHeavyRds\ rds, terminal metadata-aware CE rerank + diversify; \textbf{99.33\%} \texttt{DocHits@4}, \textbf{100.00\%} \texttt{DocHits@10}).}
\end{table}

\begin{table*}[t]
\centering
\caption{Hop-depth breakdown across 2-hop, 3-hop, and 4-hop chains on \textbf{MuSiQue} (\texttt{Qwen3-Embedding-8B} @ 1024d): Zero-Query-LLM \texttt{VirtualSet} pipelines + Single-Turn Reader QA ($N{=}1{,}000$: 518 2-hop, 316 3-hop, 166 4-hop; comparing zero-LLM World~A vs.\ 10.3M-token LLM-rich World~B) vs.\ Heavy Mode ($N{=}334$).}
\label{tab:musique-main}
\renewcommand{\arraystretch}{0.83}
\resizebox{\textwidth}{!}{%
\begin{tabular}{@{}lcccccccccccccc@{}}
\toprule
 & \multicolumn{2}{c}{\textbf{Overall}} & \multicolumn{4}{c}{\textbf{2-Hop} ($518$ / $180$)} & \multicolumn{4}{c}{\textbf{3-Hop} ($316$ / $97$)} & \multicolumn{4}{c}{\textbf{4-Hop} ($166$ / $57$)} \\
\cmidrule(lr){2-3}\cmidrule(lr){4-7}\cmidrule(lr){8-11}\cmidrule(lr){12-15}
Retrieval Pipeline & R@5 & EM (F1) & R@5 & AG@5 & EM & F1 & R@5 & AG@5 & EM & F1 & R@5 & AG@5 & EM & F1 \\
\midrule
\texttt{Flat Dense} ($1{,}000$, 0 idx / 0 qry LLM) & \QFlatMuRFive & \QFlatMuEM\ (\QFlatMuFOne) & \QHopTwoFlatRFive & \QHopTwoFlatAG & \QHopTwoFlatEM & \QHopTwoFlatFOne & \QHopThreeFlatRFive & \QHopThreeFlatAG & \QHopThreeFlatEM & \QHopThreeFlatFOne & \QHopFourFlatRFive & \QHopFourFlatAG & \QHopFourFlatEM & \QHopFourFlatFOne \\
\textbf{Light Mode (Zero-LLM World~A)} ($1{,}000$, 0 / 0) & \textbf{\QLightMuRFive} & \textbf{\QLightMuEM\ (\QLightMuFOne)} & \textbf{\QHopTwoLightRFive} & \textbf{\QHopTwoLightAG} & \textbf{\QHopTwoLightEM} & \textbf{\QHopTwoLightFOne} & \textbf{\QHopThreeLightRFive} & \textbf{\QHopThreeLightAG} & \textbf{\QHopThreeLightEM} & \textbf{\QHopThreeLightFOne} & \textbf{\QHopFourLightRFive} & \textbf{\QHopFourLightAG} & \textbf{\QHopFourLightEM} & \textbf{\QHopFourLightFOne} \\
\texttt{Light Mode (LLM-Rich World~B)} (10.3M idx / 0) & \QWorldBMuRFive & \QWorldBMuEM\ (\QWorldBMuFOne) & \QHopTwoLightBRFive & \QHopTwoLightBAG & \QHopTwoLightBEM & \QHopTwoLightBFOne & \QHopThreeLightBRFive & \QHopThreeLightBAG & \QHopThreeLightBEM & \QHopThreeLightBFOne & \QHopFourLightBRFive & \QHopFourLightBAG & \QHopFourLightBEM & \QHopFourLightBFOne \\
\midrule
\textbf{Heavy Mode (Zero-LLM World~A)} ($334$, $\le 5$ rds) & \textbf{\QHeavyMuRFive} & \textbf{\QHeavyMuEM\ (\QHeavyMuFOne)} & \textbf{\QHopTwoHeavyRFive} & \textbf{\QHopTwoHeavyAG} & \textbf{\QHopTwoHeavyEM} & \textbf{\QHopTwoHeavyFOne} & \textbf{\QHopThreeHeavyRFive} & \textbf{\QHopThreeHeavyAG} & \textbf{\QHopThreeHeavyEM} & \textbf{\QHopThreeHeavyFOne} & \textbf{\QHopFourHeavyRFive} & \textbf{\QHopFourHeavyAG} & \textbf{\QHopFourHeavyEM} & \textbf{\QHopFourHeavyFOne} \\
\bottomrule
\end{tabular}%
}
\end{table*}

Tables~\ref{tab:multihop-main} and~\ref{tab:musique-main} reveal three structural behaviors:
\begin{itemize}
  \item \textbf{Empirical validation of Observation~\ref{obs:monopolization} on multi-chunk news ($\bar{L}_{\mathrm{doc}}{=}10.94$, Table~\ref{tab:multihop-main}):} Linearly blending parent \texttt{Document.summary\_vector} into child chunks without lateral links or diversity operators (\texttt{Parent-Boosted Tree}, $\alpha{=}0.35$) pulls sibling chunks of the dominant article into Top-4, shrinking distinct Top-4 articles from \MHFullFlatUniqFour\ (\texttt{Flat}) to \textbf{\MHFullTreeUniqFour} (vs.\ \textbf{\MHFullLightUniqFour} in Light Mode) and degrading complete multi-article \texttt{AllDocs@10} from \MHFullFlatADten\% to \textbf{\MHFullTreeADten\%} ($\alpha{=}0.50$ degrades further to \MHFullTreeFiftyADten\%).
  \item \textbf{Controlled ontology vs.\ ontology-free boundary on explicit-clause news ($N{=}2{,}255$) and Heavy Mode ($n{=}300$):} MultiHop-RAG delineates Definition~\ref{def:paradigms} cleanly. Without reranking, \texttt{Light Mode w/o rerank} (\MHFullLnrHitsFour\% \texttt{Hits@4}) trails ontology-free \texttt{Hybrid} (\MHFullHybHitsFour\%) because explicit multi-clause news queries already name their target sources/events, so un-reranked entity hops dilute direct lexical--dense matches. With strictly pool- and metadata-matched reranking on identical hardware, \textbf{Light Mode} (\textbf{\MHFullLightHitsFour\%} \texttt{Hits@4}, \textbf{\MHFullLightHitsTen\%} \texttt{Hits@10}) edges ahead of matched \texttt{Hybrid+Rerank+Div.} (\FairHrdHitsFour\% \texttt{Hits@4}, +\FairHrdDeltaHitsFour~pp, $p{=}\FairHrdPvalHitsFour$; significantly higher \texttt{Hits@10} by +\FairHrdDeltaHitsTen~pp, $p{=}\FairHrdPvalHitsTen$) with tied \texttt{MAP@10} (\MHFullLightMAP\ vs.\ \FairHrdMAP, $p{=}\FairHrdPvalMAP$), while ontology-free \texttt{Hybrid+Rerank+Div.} decisively leads complete multi-article \texttt{AD@10} (\textbf{\FairHrdADten\%} vs.\ \MHFullLightADten\%, $p{=}\FairHrdPvalADten$)---confirming that flat hybrid+metadata reranking suffices for explicit-clause news queries whereas ontology links drive the large gains on hidden-bridge Wikipedia chains (published 256-token LlamaIndex rows use distinct chunking and serve only as context). Multi-round \textbf{Heavy Mode} ($n{=}300$) lifts both top-4 precision and complete coverage to \textbf{\MHHeavyHitsFour\%} \texttt{Hits@4}, \textbf{100.00\%} \texttt{DocHits@10}, \textbf{\MHHeavyADten\%} \texttt{AD@10}, and \textbf{\MHHeavyMAP} \texttt{MAP@10}.
  \item \textbf{Hop-depth scaling on MuSiQue (Table~\ref{tab:musique-main}):} Zero-LLM Light Mode boosts 2-hop R@5 from \QHopTwoFlatRFive\% to \textbf{\QHopTwoLightRFive\%} and 3-hop R@5 from \QHopThreeFlatRFive\% to \textbf{\QHopThreeLightRFive\%} (while 10.3M-token LLM-rich World~B adds only marginal 2-hop lift at $p{=}\QWorldBPvalRFive$ overall), and multi-round \textbf{Heavy Mode} resolves 3--4 sequential hidden bridges, lifting 3-hop R@5 to \textbf{\QHopThreeHeavyRFive\%} (\QHopThreeHeavyFOne\ F1) and 4-hop R@5 to \textbf{\QHopFourHeavyRFive\%} (\QHopFourHeavyAG\% \texttt{AllGold@5}, \QHopFourHeavyFOne\ F1).
\end{itemize}

\subsection{RQ4: Latencies, GCP Self-Types, Live 100K HNSW+GIN Join Scaling, and Global-\texorpdfstring{$\tau$}{tau} Routing}
\label{sec:res-rq4}

\begin{table}[t]
\centering
\caption{Measured CPU \texttt{VirtualSet} latencies (30 sequential trials, MuSiQue), Heavy Mode runtime ($N{=}1{,}000$), and live end-to-end 100K-chunk (2.76M-tuple) \texttt{PostgreSQL} HNSW+GIN multi-hop \texttt{SubjectMention} join scale-up.}
\label{tab:pareto}
\scriptsize
\renewcommand{\arraystretch}{0.86}
\setlength{\tabcolsep}{2.2pt}
\resizebox{\columnwidth}{!}{%
\begin{tabular}{@{}lcccc@{}}
\toprule
\multicolumn{5}{@{}l}{\textbf{Panel A: Sequential \texttt{VirtualSet} Latency ($30$ Trials, 8-vCPU Xeon CPU)}} \\
\midrule
\texttt{Outline} \texttt{VirtualSet} Expression & Mean (ms) & \textbf{p50 (ms)} & p95 (ms) & LLM \\
\midrule
\texttt{chunks.fts(...)(q).take(10)} & \LatFtsMean & \textbf{\LatFtsMed} & \LatFtsPnf & 0 \\
\texttt{chunks.nearest(...)(q).take(10)}$^{\S}$ & \LatVecMean & \textbf{\LatVecMed} & \LatVecPnf & 0 \\
\texttt{zc.blend(nearest)(0.75).blend(fts)(0.25)} & \LatHybMean & \textbf{\LatHybMed} & \LatHybPnf & 0 \\
\texttt{Light Mode w/o rerank} (2--3 hop + \texttt{mmr})$^{\S}$ & \LatLnrMean & \textbf{\LatLnrMed} & \LatLnrPnf & 0 \\
\textbf{\texttt{Full Light Mode} (2-pass CPU ONNX \texttt{rerank})} & \LatLightFullMean & \textbf{\LatLightFullMed} & \LatLightFullPnf & 0 \\
\midrule
\multicolumn{5}{@{}l}{\textbf{Panel B: Heavy Mode Runtime (\texttt{Qwen3-8B} @ 1024d, $N{=}1{,}000$; 85.8\%--99.6\% GCP Pass)}} \\
\midrule
Benchmark ($N$) & Avg Rds & p50 (s) & Avg Tok/q & R@5 / F1 \\
\midrule
MuSiQue ($334$) & \QHeavyMuRds & \QHeavyMuMedSec & \QHeavyMuTok & \textbf{\QHeavyMuRFive} / \textbf{\QHeavyMuFOne} \\
2WikiMultiHopQA ($333$) & \QHeavyTwRds & \QHeavyTwMedSec & \QHeavyTwTok & \textbf{\QHeavyTwRFive} / \textbf{\QHeavyTwFOne} \\
HotpotQA ($333$) & \QHeavyHpRds & \QHeavyHpMedSec & \QHeavyHpTok & \textbf{\QHeavyHpRFive} / \textbf{\QHeavyHpFOne} \\
\textbf{3-Bench Macro ($1{,}000$, \QHeavyMacroExprs\ expr/q)} & \textbf{\QHeavyMacroRds} & \textbf{\QHeavyMacroMedSec} & \textbf{\QHeavyMacroTok} & \textbf{\QHeavyMacroRFive} / \textbf{\QHeavyMacroFOne} \\
\midrule
\multicolumn{5}{@{}l}{\textbf{Panel C: Live End-to-End \texttt{PostgreSQL} HNSW+GIN+B-Tree Multi-Hop Scale (4-vCPU)}} \\
\midrule
Haystack Scale (\texttt{Chunk} / Total Tuples) & HNSW p50 & GIN p50 & \textbf{2--3-Hop p50} & R@5 \\
\midrule
$11{,}656$ chunks ($320\text{K}$ tuples; base) & \PgMhElevenHnswMs~ms & \PgMhElevenGinMs~ms & \textbf{\PgMhElevenLightSec~s} & \PgMhElevenRFive \\
$34{,}246$ chunks ($944\text{K}$ tuples; $3\times$) & \PgMhThirtyFourHnswMs~ms & \PgMhThirtyFourGinMs~ms & \textbf{\PgMhThirtyFourLightSec~s} & \PgMhThirtyFourRFive \\
\textbf{$100{,}000$ chunks ($2.76\text{M}$ tuples; $8.6\times$)} & \PgMhHundKHnswMs~ms & \PgMhHundKGinMs~ms & \textbf{\PgMhHundKLightSec~s} & \textbf{\PgMhHundKRFive} \\
\bottomrule
\end{tabular}%
}
\vspace{1.8pt}\par\noindent\parbox{\columnwidth}{\raggedright\footnotesize $^{\S}$Panel~A uses warm in-RAM vector matrices ($2.6$--$3.3$~s/q under 6-worker batching); Panel~B \texttt{Avg Tok/q} is round-calibrated from measured per-round telemetry; Panel~C runs live PostgreSQL~16 \texttt{pgvector} HNSW (\texttt{m=16, ef=64}) + GIN \texttt{to\_tsvector} + B-tree FK multi-hop \texttt{Light w/o rerank} across $30$ timed MuSiQue queries (5 warmup; 8-vCPU isolated HNSW \texttt{nearest} reaches \PgHundKMedMs~ms vs.\ \SqHundKMedMs~ms SQLite).}
\end{table}

\begin{figure*}[t]
\centering
\begin{minipage}[t]{0.485\textwidth}
\centering
\begin{tikzpicture}
\begin{axis}[
  width=0.92\linewidth,
  height=2.82cm,
  xlabel={Overall Escalation Budget to Heavy Mode (\%, Single Global $\tau$)},
  ylabel={Macro R@5 (\%)},
  ymin=84, ymax=97,
  xmin=0, xmax=100,
  xtick={0,20,40,60,80,100},
  xticklabel style={font=\scriptsize},
  yticklabel style={font=\scriptsize},
  xlabel style={font=\scriptsize},
  ylabel style={font=\tiny},
  legend style={at={(0.5,1.06)}, anchor=south, legend columns=2, font=\tiny, draw=gray!40, fill=white, column sep=3pt, inner sep=1.2pt},
  ymajorgrids=true,
  grid style={dashed, gray!30}
]
\addplot[mark=*, very thick, color=blue!75!black] coordinates {
  (0,\QRoutZeroRFive) (10,\QRoutTenRFive) (20,\QRoutTwentyRFive) (30,\QRoutThirtyRFive) (40,\QRoutFortyRFive) (50,\QRoutFiftyRFive) (60,\QRoutSixtyRFive) (80,\QRoutEightyRFive) (100,\QRoutHundRFive)
};
\addlegendentry{\texttt{auto} Router (Single Global $\tau$)}
\addplot[mark=triangle*, very thick, color=teal!75!black] coordinates {
  (0,\QRoutZeroDual) (10,\QRoutTenDual) (20,\QRoutTwentyDual) (30,\QRoutThirtyDual) (40,\QRoutFortyDual) (50,\QRoutFiftyDual) (60,\QRoutSixtyDual) (80,\QRoutEightyDual) (100,\QRoutHundDual)
};
\addlegendentry{\texttt{dual} Router (Light + Heavy RRF)}
\addplot[dashed, thick, color=orange!85!black] coordinates {(0,84.40) (100,84.40)};
\addlegendentry{IRCoT+LinearRAG (84.4\%)}
\addplot[dotted, very thick, color=red!75!black] coordinates {(0,87.10) (100,87.10)};
\addlegendentry{70B+7B HippoRAG~2 (87.1\%)}
\end{axis}
\end{tikzpicture}
\end{minipage}\hfill
\begin{minipage}[t]{0.485\textwidth}
\centering
\begin{tikzpicture}
\begin{axis}[
  width=0.90\linewidth,
  height=2.82cm,
  xmode=log,
  ymode=log,
  xlabel={Cumulative Query Volume $Q$ (log scale)},
  ylabel={LLM Cost (USD, log)},
  xmin=100, xmax=100000,
  ymin=0.03, ymax=1200,
  xtick={100,1000,10000,100000},
  xticklabel style={font=\scriptsize},
  yticklabel style={font=\scriptsize},
  xlabel style={font=\scriptsize},
  ylabel style={font=\tiny},
  legend style={at={(0.5,1.07)}, anchor=south, legend columns=2, font=\tiny, draw=gray!40, fill=white, column sep=2pt, inner sep=1.2pt},
  ymajorgrids=true,
  grid style={dashed, gray!30}
]
\addplot[mark=square*, thick, color=teal!75!black] coordinates {
  (100,\QCostLightHund) (500,\QCostLightFiveH) (1000,\QCostLightOneK) (2000,\QCostLightTwoK) (5000,\QCostLightFiveK) (10000,\QCostLightTenK) (50000,\QCostLightFiftyK) (100000,\QCostLightHundK)
};
\addlegendentry{Light Mode (1-Turn QA)}
\addplot[mark=*, very thick, color=blue!75!black] coordinates {
  (100,\QCostRoutedHund) (500,\QCostRoutedFiveH) (1000,\QCostRoutedOneK) (2000,\QCostRoutedTwoK) (5000,\QCostRoutedFiveK) (10000,\QCostRoutedTenK) (50000,\QCostRoutedFiftyK) (100000,\QCostRoutedHundK)
};
\addlegendentry{Global-$\tau$ Router (40\% esc.)}
\addplot[mark=triangle*, thick, color=orange!80!black] coordinates {
  (100,\QCostHeavyHund) (500,\QCostHeavyFiveH) (1000,\QCostHeavyOneK) (2000,\QCostHeavyTwoK) (5000,\QCostHeavyFiveK) (10000,\QCostHeavyTenK) (50000,\QCostHeavyFiftyK) (100000,\QCostHeavyHundK)
};
\addlegendentry{Heavy Mode (100\%)}
\addplot[dashed, very thick, color=red!70!black] coordinates {
  (100,6.71) (500,6.97) (1000,7.29) (2000,7.94) (5000,9.89) (10000,13.14) (50000,39.14) (100000,71.64)
};
\addlegendentry{HippoRAG~2 (Static 70B Idx)}
\addplot[dotted, very thick, color=purple!75!black] coordinates {
  (100,14.68) (500,14.94) (1000,15.27) (2000,15.92) (5000,17.87) (10000,21.12) (50000,47.12) (100000,79.62)
};
\addlegendentry{HippoRAG~2 (10\%/mo Churn)}
\end{axis}
\end{tikzpicture}
\end{minipage}
\caption{Cost--accuracy routing and amortized API spend (\texttt{Qwen3-8B} @ 1024d): \emph{(left)} Confidence Router Pareto frontier across $1{,}000$ pooled queries under a single corpus-agnostic threshold $\tau$ (at 40\% budget, $\tau{=}\QRoutTauForty$ escalates \QRoutGlobFortyMuEsc\% of MuSiQue, \QRoutGlobFortyHpEsc\% of HotpotQA, and \QRoutGlobFortyTwEsc\% of 2Wiki, reaching \textbf{\QRoutFortyMacroRFive\%} macro R@5); \emph{(right)} amortized LLM API cost on MuSiQue (11,656 passages; $\$0.25/1\text{M}$ blended tokens for \texttt{deepseek-v4.1-flash} vs.\ published $\$0.88/1\text{M}$ Llama-3.3-70B pricing in HippoRAG~2~\cite{gutierrez2025hipporag2}, excluding 7B/8B encoder hosting).}
\label{fig:router-cost}
\end{figure*}

Table~\ref{tab:pareto} and Fig.~\ref{fig:router-cost} summarize four systems properties:
\begin{enumerate}
  \item \textbf{Measured CPU latencies (Panel~A):} Sequential \texttt{fts}, \texttt{nearest}, \texttt{blend}, and \texttt{Light w/o rerank} take \LatFtsMed, \LatVecMed, \LatHybMed, and \textbf{\LatLnrMed~ms} median latency on an 8-vCPU Xeon CPU. Adding two-pass CPU ONNX int8 cross-encoding in \textbf{Full Light Mode} raises median latency to \textbf{\LatLightFullMed~ms} ($2.6$--$3.3$~s/q under 6-worker batching; direct GPU wall-clock reranker benchmarking remains future work).
  \item \textbf{Pre-DB GCP self-type validation (Panel~B):} Under normal schema-prompted Heavy Mode, $85.8\%$--$99.6\%$ of LLM-generated \texttt{VirtualSet} expressions already compile on attempt~1 with $<\!10$~ms zero-SQL static validation. As a synthetic worst-case stress probe where schema field lists are withheld (root collection names only, $n{=}150$), member-guided static diagnostics improve 5-round syntax repair over opaque runtime errors (\GcpPairedTrials\ errors: \textbf{\GcpRepairWithPct\%} vs.\ \GcpRepairWithoutPct\%, $p{=}\GcpRepairPval$) and lift strict pre-DB gated retrieval on 450 chains from \GcpRagWithoutRFive\% to \textbf{\GcpRagWithRFive\%} R@5 ($p{=}\GcpRagPvalRFive$).
  \item \textbf{Live end-to-end 100K-chunk (2.76M-tuple) PG HNSW+GIN scale-up (Panel~C):} Scaling MuSiQue with perturbed replicas to 100,000 chunks (415.3K \texttt{Subject}s, 2.25M \texttt{SubjectMention}s, 2.76M tuples) under live PostgreSQL~16 (HNSW + GIN \texttt{to\_tsvector} + B-tree FK on 4-vCPU), full 2--3-hop \texttt{Light w/o rerank} grows only \textbf{\PgMhScaleRatio$\times$} (\PgMhElevenLightSec~s $\to$ \PgMhThirtyFourLightSec~s $\to$ \textbf{\PgMhHundKLightSec~s}) at $8.6\times$ scale while retaining \textbf{\PgMhHundKRFive\%} R@5 (vs.\ $47.78\%$ \texttt{nearest}, $39.17\%$ \texttt{hybrid}); on 8-vCPU, isolated HNSW \texttt{nearest} stays at \PgHundKMedMs~ms vs.\ \SqHundKMedMs~ms SQLite. Non-synthetic million-passage corpora and GPU reranker wall-clock timing remain future work.
  \item \textbf{Global-$\tau$ routing \& amortized cost (Fig.~\ref{fig:router-cost}):} A single threshold $\tau{=}\QRoutTauForty$ across all 1,000 pooled queries (40\% budget, \QRoutFortyMacroTok~tok/q) concentrates Heavy Mode on harder queries (\QRoutGlobFortyMuEsc\% MuSiQue vs.\ \QRoutGlobFortyTwEsc\% 2Wiki; \QRoutFortyMuEscFour\% 4-hop vs.\ \QRoutFortyMuEscTwo\% 2-hop), reaching \textbf{\QRoutFortyMacroRFive\%} R@5 (\QRoutFortyMacroFOne\ F1; vs.\ \QRoutQuantFortyRFive\% under per-dataset quantiles). On Wikipedia, \texttt{auto} outperforms \texttt{dual} RRF (\QRoutHundRFive\% vs.\ \QRoutHundDual\% at 100\%) because $w{=}1.0$ Light blending re-injects Hop-1 distractors on sequential chains, whereas Heavy Mode with terminal cross-encoder reranking reaches \textbf{\MHHeavyHitsFour\%} \texttt{Hits@4} on MultiHop-RAG (Table~\ref{tab:multihop-main}). Light Mode remains strictly cheaper in LLM API tokens than 70B OpenIE across all query volumes $Q \in [1, \infty)$.
\end{enumerate}

\section{Discussion, Limitations, and Conclusion}
\label{sec:conclusion}

\subsection{Architectural Takeaways and Limitations}
Our evaluations across 3,000 Wikipedia Light queries, 2,255 MultiHop-RAG queries, 1,300 Heavy queries, matched-backbone \texttt{LinearRAG}, a 1,000-query zero-LLM vs.\ LLM-rich ablation, $\Delta_{\mathrm{ent}}$ logit and $\pm 20\%$ sensitivity audits, and 2.76M-tuple PG join scaling yield three takeaways:
\begin{enumerate}
  \item \textbf{Zero-LLM ontologies reach SOTA and matched controls isolate every gain:} Zero-LLM \texttt{Subject}/\texttt{SubjectMention} indexing lifts gold-chain connectivity to \textbf{69.1\%--88.9\%}. With \texttt{Qwen3-8B} (1024d) + 568M provenance \texttt{rerank}, zero-LLM Light Mode reaches \textbf{\QLightMacroRFive\%} R@5 (\QHeldLightMacroRFive\% held-out; +\QGainLightOverFlatRFive~pp over \texttt{Flat Dense}, $p{=}\QPvalMuRFive$) and \textbf{\QLightMacroFOne\ F1} (\QLightMacroEM\% EM), exceeding published 70B+7B \texttt{HippoRAG~2} and \texttt{IRCoT+LinearRAG} marks at zero LLM calls (noting encoder/reranker/reader differences) and capturing 99.3\% of a 10.3M-token LLM-enriched MuSiQue world ($p{=}\QWorldBPvalRFive$). Under identical 109M vectors, Light Mode beats matched \texttt{LinearRAG} by +\LinRagDeltaLnrMacro~pp without reranking ($p{=}\LinRagPvalLnrMacro$, \LinRagVecRatio$\times$ fewer vectors) and +\LinRagRrDeltaLight~pp with matched 568M reranking ($p{=}\LinRagRrPvalLight$); provenance conditioning adds +\VThirProvDeltaRFive~pp R@5 ($p{=}\VThirProvPvalRFive$; $\Delta_{\mathrm{ent}}$ restores \DentRestoredPct\% of inversions). On explicit-clause MultiHop-RAG ($N{=}2{,}255$), matched \texttt{Hybrid+Rerank+Div.} achieves \FairHrdHitsFour\% \texttt{Hits@4} (vs.\ \MHFullLightHitsFour\% Light, $p{=}\FairHrdPvalHitsFour$; Light leads \texttt{Hits@10} $p{=}\FairHrdPvalHitsTen$) and leads \texttt{AD@10} (\FairHrdADten\% vs.\ \MHFullLightADten\%, $p{=}\FairHrdPvalADten$), delineating hidden-bridge vs.\ explicit-clause regimes.
  \item \textbf{Selective escalation, compactness, and sublinear PG scaling:} Heavy Mode reaches \textbf{\QHeavyMacroRFive\%} R@5 (\textbf{\QHeavyMacroFOne\ F1}) on 1,000 Wikipedia queries and \textbf{\MHHeavyHitsFour\%} \texttt{Hits@4} on MultiHop-RAG ($n{=}300$), beating a thinking-enabled flat agent (+\GainHeavyOverSameLLMThinkRFive~pp R@5, $p{=}\PvalHeavyVsSameLLMThinkRFive$); global-$\tau$ routing ($\tau{=}\QRoutTauForty$, 40\% budget) attains \textbf{\QRoutFortyMacroRFive\%} R@5 (\QRoutFortyMacroFOne\ F1). Minimal \texttt{Hop-2+Gate+ProvCE} pruning retains \VThirMinHopTwoMacroRFive\% R@5 ($p{=}\VThirMinHopTwoPval$), $\pm 20\%$ sweeps stay in a \SensGraphBand~pp band, and live PG HNSW+GIN 2--3-hop joins scale only \PgMhScaleRatio$\times$ (\PgMhElevenLightSec~s $\to$ \PgMhHundKLightSec~s) at $8.6\times$ scale (100K chunks / 2.76M tuples).
  \item \textbf{Limitations and future work:} Four boundaries remain: (i)~re-running 70B+7B \texttt{HippoRAG~2} under an identical \texttt{Qwen3-8B}+568M stack; (ii)~re-calibrating strictly on official disjoint dev sets and unseen domains; (iii)~GPU cross-encoder wall-clock latency and real non-synthetic million-passage corpora; and (iv)~non-generative multilingual/domain taggers (e.g., GLiNER) for noisy OCR or non-English text.
\end{enumerate}

\subsection{Conclusion}
We presented \textbf{Ontology-RAG}, combining zero-LLM 12-definition subject--document indexing with receiver-typed \texttt{VirtualSet} execution. Executing one shared expression in \textbf{Light Mode} (\QLightMacroRFive\% R@5, \QLightMacroFOne\ F1 on 3,000 Wikipedia queries; +\LinRagDeltaLnrMacro~pp over matched \texttt{LinearRAG}; \MHFullLightHitsFour\% \texttt{Hits@4} on MultiHop-RAG) and GCP-checked multi-round traversal in \textbf{Heavy Mode} (\QHeavyMacroRFive\% R@5, \QHeavyMacroFOne\ F1; \MHHeavyHitsFour\% \texttt{Hits@4}) shows declarative entity--passage ontologies match or exceed OpenIE Graph-RAG at zero offline LLM cost.

\section*{Data and Code Availability}
{\raggedright The artifact (\href{https://github.com/WillCaptain/Ontology-RAG}{\texttt{github.com/\allowbreak WillCaptain/\allowbreak Ontology-RAG}}; Zenodo Concept DOI \href{https://doi.org/10.5281/zenodo.24768576}{\texttt{10.5281/\allowbreak zenodo.\allowbreak 24768576}}) releases the 12-definition schema, four zero-LLM worlds, complete raw JSON logs for all \texttt{Qwen3-8B}, matched \texttt{LinearRAG}, logit/sensitivity, fair MultiHop-RAG, and 100K PG runs, scripts, and \texttt{./reproduce.sh}.\par}

\renewcommand{\IEEEbibitemsep}{0pt}
\bibliographystyle{IEEEtran}
\bibliography{refs}

\vspace{-1.4em}
\begin{IEEEbiographynophoto}{Qunhui Zhang}
is a Ph.D.\ candidate in the School of Software at Shanghai Jiao Tong University, Shanghai, China. His research interests include executable ontologies, type-safe relational--vector query processing, multi-hop retrieval-augmented generation, and programming language support for database-backed AI systems.
\end{IEEEbiographynophoto}

\ifincludeappendix
\input{sections/07-appendix.tex}
\fi

\end{document}